\documentclass[journal,onecolumn,twoside]{IEEEtran}
\usepackage{setspace}
\usepackage[table]{xcolor}
\usepackage{cite}
\usepackage{amsmath}
\usepackage{amssymb}
\usepackage{amsthm}
\usepackage{tikz}
\usepackage{cases}
\usepackage{bm}
\usepackage{graphicx}
    \graphicspath{{../}}
    \DeclareGraphicsExtensions{.pdf}
\usepackage[caption=false,font=footnotesize]{subfig}
\usepackage{multirow}
\usepackage{makecell}
\usepackage{mathdots}
\usepackage{booktabs}
\usepackage{url}
\usepackage{xtab}
\usepackage{pifont}
\usepackage{array}
\usepackage{placeins}
\usepackage[noend]{algpseudocode}
\usepackage{needspace}
\newcounter{mdpalgorithm}

\algrenewcommand{\algorithmicindent}{1em}
\algrenewcommand{\alglinenumber}[1]{\scriptsize #1}
\newenvironment{breakablealgorithm}[1]
  {%
   \par\addvspace{8pt}%
   \Needspace{8\baselineskip}%
   \refstepcounter{mdpalgorithm}%
   \hrule height 0.8pt\relax
   \nobreak\vspace{3pt}%
   \noindent\textbf{Algorithm~\themdpalgorithm:} #1\par
   \nobreak\vspace{3pt}%
   \hrule height 0.4pt\relax
   \nobreak\vspace{4pt}%
   \small\raggedright
  }
  {%
   \par\nobreak\vspace{4pt}%
   \hrule height 0.8pt\relax
   \par\addvspace{8pt}%
  }
\usepackage{enumerate}
\usetikzlibrary{arrows}
\usepackage{lineno} 
\usepackage{mathrsfs}
\usepackage{tikz-cd}
\usepackage{threeparttable}
\usepackage{mathtools}
\usepackage{enumitem}
\usepackage{adjustbox}
\allowdisplaybreaks[4]
\usepackage[colorlinks,
            linkcolor=blue,
            anchorcolor=blue,
            citecolor=blue,
            urlcolor=black]{hyperref}
\theoremstyle{plain}

\newtheorem{theorem}{Theorem}[section]
\newtheorem{lemma}{Lemma}[section]

\newtheorem{corollary}{Corollary} [section]
\theoremstyle{definition}
\newtheorem{example}{Example}[section]

\newtheorem{remark}{Remark}[section]

\begin{document}	
\raggedbottom
%%%\pagewiselinenumbers% 按页重新编号 
%%%%\switchlinenumbers
\title{Field Sizes of Maximum Distance Profile Convolutional Codes: Constructions and Lower Bounds}
\author{Haoming Shi,~\IEEEmembership{}
        Rongxing Qiu,~\IEEEmembership{}
        Weijun~Fang~\IEEEmembership{}
        
\IEEEcompsocitemizethanks{\IEEEcompsocthanksitem Haoming Shi, Rongxing Qiu and Weijun Fang are with the State Key Laboratory of Cryptography and Digital Economy Security, Shandong University, Qingdao, 266237, China, the Key Laboratory of Cryptologic Technology and Information Security, Ministry of Education, Shandong University, Qingdao, 266237, China and the School of Cyber Science and Technology, Shandong University, Qingdao, 266237, China (emails: 202421328@mail.sdu.edu.cn, qrx@mail.sdu.edu.cn, fwj@sdu.edu.cn).
}
\thanks{This work was supported in part by the National Key Research and Development Program of China under Grant No. 2022YFA1004900, the National Natural Science Foundation of China under Grant No. 62571301, and the Shandong Provincial Natural Science Foundation under Grant No. ZR2025QA05. {\it (Corresponding author: Weijun Fang)}.}
%\thanks{Manuscript submitted }
}

\maketitle
\begin{abstract}
Convolutional codes are well suited to delay-sensitive communication owing to their ability to recover sequentially generated data through sliding-window decoding. In this paper, we study the field-size requirements of maximum distance profile (MDP) convolutional codes of length $n$, dimension $k$, degree $\delta=k$, and memory $1$, where $k\ge2$ and $n>2k$. For every odd prime power $q\ge2n-1$, we present a unified polynomial-evaluation construction over $\mathbb F_{q^{\lceil k/2\rceil}}$, establishing the MDP property using Frobenius identities and a norm argument. Compared with the Vandermonde-Moore and improved skew-polynomial constructions over the same base field, our construction reduces the extension degree from $k$ to $\lceil k/2\rceil$. Choosing $q=\Theta(n)$ yields a field size $Q=O_k(n^{\lceil k/2\rceil})$ for fixed $k$, improving the best known general construction orders for $k\ge4$ and matching those of specialized constructions for $k=2,3$. Using projective incidence counting and quotient-space contraction, we derive some improved lower bounds on the field size $Q$. Specifically, we obtain $Q=\Omega_k(n^{2-2/k})$ for fixed $k\ge 3$ and $Q=\Omega_R(n^2/(\ln n)^2)$ for fixed rate $R=k/n\in(0,1/2)$. To the best of our knowledge, these are the first superlinear field-size lower bounds in this parameter regime. For $k=2$, we establish the sharp lower bound $Q\ge2n-1$ using finite geometric methods and provide an explicit construction in even characteristic. Together with our odd-characteristic construction, these results show that, for every integer $n\ge5$ and every prime power $Q$, an $(n,2,2)_Q$ MDP convolutional code exists if and only if $Q\ge2n-1$.

\end{abstract}

\begin{IEEEkeywords}
Convolutional codes, field-size bounds, finite geometry, maximum distance profile.
\end{IEEEkeywords}

\IEEEpeerreviewmaketitle

\section{Introduction}
\label{se1}
In communication networks, packets may be lost during transmission, compromising the reliability of data delivery\cite{paxson1999end}. Erasure codes mitigate such losses by adding redundancy, so that missing data can be recovered from the received packets \cite{byers1998digital}. A block code with minimum distance $d_{\min}$ guarantees recovery from any pattern of up to $d_{\min}-1$ symbol erasures once the unerased symbols are available. In delay-sensitive applications, it also matters when enough information becomes available for decoding. In packetized audio applications, for example, packets are generated sequentially and must be delivered in time for playback~\cite{ramjee1994adaptive}. Even when an entire block is eventually recoverable, the information needed to recover a particular source packet may arrive after its decoding deadline~\cite{ martinian2004burst}.

Convolutional codes introduce memory into the encoding process, allowing successive information blocks to be protected jointly rather than independently. With a polynomial encoder, each output block is formed from the current input block and a finite number of preceding input blocks\cite{forney1970convolutional}. This structure introduces redundancy across time and supports erasure recovery over sliding windows of the received sequence\cite{tomas2012decoding}. Two distance measures are particularly relevant: the free distance is the minimum total Hamming weight of a nonzero codeword, whereas the column distances measure the minimum Hamming weight accumulated over finite output prefixes. A large free distance does not necessarily imply optimal protection within short decoding windows. Maximum distance profile (MDP) convolutional codes address this distinction by attaining the column-distance upper bounds for the longest range of window lengths permitted by their parameters\cite{gluesing2006strongly,hutchinson2005convolutional}. These properties make MDP codes attractive for sliding-window erasure recovery. However, constructing codes with these distance guarantees over small finite fields remains a central challenge, since the required algebraic conditions must hold simultaneously across multiple output prefixes.

In this paper, we study the field-size requirements of MDP convolutional codes. Specifically, we consider codes of length $n$, dimension $k$, degree $\delta=k$, and memory $1$, where $k\geq 2$ and $n>2k$. Our goal is to construct such codes over small finite fields, establish general lower bounds on the required field size, and completely characterize the admissible field sizes for $k=2$.

\subsection{Related Work}

Early work on convolutional codes includes studies of their algebraic structure \cite{forney1970convolutional}, decoding algorithms \cite{viterbi1967error}, and distance-based construction methods \cite{costello1969construction}. Massey et al.~\cite{massey1973polynomial} later exploited connections with cyclic block codes to construct convolutional codes with large free distances. Rosenthal and Smarandache established the generalized Singleton bound and showed its attainability over sufficiently large finite fields~\cite{rosenthal1999maximum}. Building on this result, Smarandache et al.~\cite{smarandache2001constructions} constructed MDS convolutional codes using quasi-cyclic codes. Later algebraic constructions included one-dimensional and Goppa-type MDS convolutional codes~\cite{gluesing2006class,plaza2013construction}, constructions based on negacyclic and BCH codes~\cite{la2014negacyclic,la2013classical}, and partial-unit-memory MDS convolutional codes~\cite{chan2016construction}. Superregular matrices provided another approach to constructing MDS convolutional codes~\cite{lieb2020constructions}. Related algebraic methods also led to quantum MDS convolutional codes~\cite{la2013classical,zhang2015construction}.

The existence and genericity of MDP convolutional codes, together with algebraic characterizations of the MDP property, were studied in~\cite{hutchinson2005convolutional,gluesing2006strongly}. Superregular matrices, particularly triangular Toeplitz and block-Toeplitz matrices, provide an important approach to constructing MDP convolutional codes~\cite{hutchinson2008superregular,almeida2013new}. Another approach is based on generalized Vandermonde matrices, leading to weighted Reed-Solomon convolutional codes~\cite{alfarano2024weighted}.

The erasure-decoding properties of MDP convolutional codes have led to the study of reverse-MDP and complete-MDP variants~\cite{tomas2012decoding}. MDP convolutional codes have also been used in low-delay streaming constructions~\cite{badr2016layered}. Further work introduced complete $j$-MDP codes~\cite{almeida2020complete}, developed explicit and algorithmic constructions of superregular lower triangular Toeplitz matrices for low-delay wireless streaming~\cite{hansen2017superregular}, and studied systematic encoders for the related maximum sum-rank distance setting~\cite{almeida2020systematic}.

More specialized constructions have been developed to reduce the field size in the memory 1 regime. For $n>2k$ and $\delta=k$, suitable parameter choices along sequences with asymptotically fixed rate give $Q=\Theta(n^{2k})$ for the skew-polynomial construction in~\cite{chen2022convolutional} and $Q=\Theta(n^k)$ for the Vandermonde-Moore construction~\cite{luo2023construction} and the improved skew-polynomial construction~\cite{chen2023lower}.  Specialized constructions for $k=2,3$ were also studied in~\cite{cheng2026new}, achieving field sizes $\Theta(n)$ and $\Theta(n^2)$, respectively. More recently, matrix-completion methods have been explored for constructing MDP convolutional codes~\cite{dang2025matrix,dang2026design}.

Sufficient field-size bounds for the existence of MDP convolutional codes have been obtained through algebraic, probabilistic, and geometric approaches \cite{hutchinson2008superregular,lieb2019necessary,castaneda2021existence}. On the converse side, Chen~\cite{chen2023lower} proved the lower bound $Q=\Omega_L(n^{L-1})$ for fixed maximum profile length $L$, ruling out linear field-size growth when $L\ge3$. In the memory 1 setting considered here, the MDP criterion in~\cite{gluesing2006strongly} implies the existence of an associated $[2n-k,k]_Q$ MDS block code, yielding the lower bound $Q\ge 2n-2k+1$.

Despite these advances, the general constructions in~\cite{luo2023construction,chen2023lower} for memory 1 MDP convolutional codes with $\delta=k$ and $n>2k$ still use fields of size $Q=q^k$, where the base-field size $q$ can be chosen proportional to $n$. Smaller-field constructions are available for $k=2,3$~\cite{cheng2026new}, but these constructions do not extend to general $k$. On the converse side, the general lower bounds discussed above yield only linear lower bounds in $n$ in this $L=1$ regime. To the best of our knowledge, no superlinear field-size lower bound was previously known in this parameter range. Moreover, for $k=2$, the available constructions and lower bounds establish that the minimum field size grows linearly with $n$, but leave its exact value undetermined for general $n$. These limitations motivate our study of smaller-field constructions for general $k$, stronger field-size lower bounds, and a complete characterization of the admissible field sizes for $k=2$.

\subsection{Main Contributions}

In this paper, we study the field-size requirements of $(n,k,k)$ MDP convolutional codes with $k\ge2$ and $n>2k$. Our main contributions are summarized as follows.

\begin{itemize}
    \item  On the construction side, we present a family of $(n,k,k)$ MDP convolutional codes over $\mathbb{F}_{q^{\lceil k/2\rceil}}$ for every odd prime power $q\ge2n-1$. The construction is based on polynomial evaluation, and the MDP property is established using Frobenius identities and a norm argument. Compared with the constructions in~\cite{luo2023construction,chen2023lower} over the same base field, our construction reduces the extension degree from $k$ to $\lceil k/2\rceil$. For fixed $k\ge4$, choosing $q=\Theta(n)$ reduces the field size from $\Theta_k(n^k)$ to $\Theta_k(n^{\lceil k/2\rceil})$. For $k=2,3$, choosing $q$ proportional to $n$ gives field sizes $\Theta(n)$ and $\Theta(n^2)$, respectively, matching the growth orders of the specialized constructions in~\cite{cheng2026new}. For general $k$, along parameter sequences with fixed rate $R=k/n\in(0,1/2)$, choosing $q=\Theta(n)$ gives $Q=2^{\frac{R}{2}n\log_2 n+O(n)}$. Thus, the leading coefficient of $n\log_2 n$ in $\log_2 Q$ is reduced from $R$ to $R/2$ compared with the general explicit constructions in~\cite{luo2023construction,chen2023lower}. For the more restricted parameter sequences specified in Remark~\ref{rem:construction-field-size}, we further obtain the sharper two-sided estimate $Q=\Theta\!\left( 2^{\lceil \delta/2\rceil\log_2(2n)} \right)$. 

    \item On the converse side, we derive lower bounds on the field size $Q$ required for $(n,k,k)$ MDP convolutional codes. By translating the nonvanishing conditions on admissible minors into a point-hyperplane incidence problem in $\operatorname{PG}(k-1,Q)$, we establish a general field-size lower bound and further refine it using exact incidence counts at the original column points. Using quotient-space contraction, we show that these bounds remain valid when $(n,k)$ is replaced by $(n-k+r,r)$ for every integer $2\le r\le k$. In particular, we obtain
\[
Q^r>\binom{n-k+r}{r-1}\binom{n-k+r-2}{r-1},
\qquad 2\le r\le k.
\]
Taking $r=k$ yields $Q=\Omega_k(n^{2-2/k})$ for every fixed $k\ge3$. For a fixed code rate $R=k/n\in(0,1/2)$, taking $r=\lceil\ln(n-k)\rceil$ yields $Q=\Omega_R(n^2/(\ln n)^2)$. To the best of our knowledge, these are the first superlinear field-size lower bounds for $(n,k,k)$ MDP convolutional codes with $n>2k$ in both regimes.

    \item For $k=2$, we completely characterize the admissible field sizes for $(n,2,2)$ MDP convolutional codes. By analyzing the secant directions of two affine $(n-1)$-arcs obtained by projection from distinct centers in $\operatorname{PG}(3,Q)$, we sharpen the general lower bound from $Q\ge2n-3$ to $Q\ge2n-1$. A key step in the proof is to establish a rigidity property of affine arcs that determine the same set of secant directions. We further present an explicit construction based on the absolute trace map for every even prime power $Q\ge2n$. Together with our construction in odd characteristic, these results show that, for every integer $n\ge5$ and every prime power $Q$, an $(n,2,2)_Q$ MDP convolutional code exists if and only if $Q\ge2n-1$.

\end{itemize}
Table~\ref{tab:field-size-comparison} compares the field sizes of our construction with those of existing explicit constructions. Except for entries~8 and~9, the estimates are given along suitable parameter sequences with fixed code rate $R=k/n$, which may vary across entries. For entry~10, we consider parameter sequences for which $2n-1$ is a prime power and choose $q=2n-1$, as detailed in Remark~\ref{rem:construction-field-size}.

\begin{table}[t]
\centering
\caption{Field Sizes of Explicit Constructions of $(n,k,\delta)_Q$
MDP Convolutional Codes with Rate $R=k/n$}
\label{tab:field-size-comparison}
\begingroup
\small
\setlength{\tabcolsep}{5pt}
\renewcommand{\arraystretch}{1.2}
\begin{tabular}{@{}cccc@{}}
\toprule
No. & Degree $\delta$ & Field size $Q$ & Reference\\
\midrule
1 & $k\mid\delta$
  & $\Theta\!\left(2^{(R^{-1}\delta+n)^2}\right)$
  & \cite{gluesing2006strongly}\\
2 & $k\mid\delta$
  & $\Theta\!\left(2^{2^{R^{-1}\delta+n+1}}\right)$
  & \cite{almeida2013new}\\
3 & any $\delta$
  & $\Theta\!\left(
      2^{\frac{11}{24}(\delta Rn+\delta^3/(Rn))\log_2 n}
    \right)$
  & \cite{alfarano2024weighted}\\
4 & $\delta=k$
  & $\Theta\!\left(2^{\frac14\delta^2\log_2 n}\right)$
  & \cite{alfarano2024weighted}\\
5 & $\delta=k$
  & $\Theta\!\left(2^{2\delta\log_2 n}\right)$
  & \cite{chen2022convolutional}\\
6 & $\delta=k$
  & $\Theta\!\left(2^{\delta\log_2 n}\right)$
  & \cite{luo2023construction}\\
7 & $\delta=k$
  & $\Theta\!\left(2^{\delta\log_2 n}\right)$
  & \cite{chen2023lower}\\
8 & $\delta=k\in\{2,3\}$
  & $\Theta\!\left(2^{(\delta-1)\log_2 n}\right)$
  & \cite{cheng2026new}\\
9 & $\delta=k\in\{2,3\}$
  & $\Theta\!\left(2^{\delta\log_2 n}\right)$
  & \cite{dang2026design}\\
10 & $\delta=k$
   & $\Theta\!\left(
       2^{\lceil\delta/2\rceil\log_2(2n)}
     \right)$
   & \begin{tabular}[c]{@{}c@{}}
       Theorem~\ref{thm:construction-mdp}\\[-2pt]
       Remark~\ref{rem:construction-field-size}
     \end{tabular}\\
\bottomrule
\end{tabular}
\endgroup
\end{table}

\subsection{Organization of the Paper}

The remainder of this paper is organized as follows. Section~\ref{sec2} reviews the necessary background on convolutional codes and the MDP property. In Section~\ref{sec3}, we present our construction over fields of odd characteristic, establish the MDP property of the resulting codes, and provide a construction algorithm and illustrative examples. We derive general field-size lower bounds and examine their asymptotic behavior in Section~\ref{sec4} and then completely characterize the admissible field sizes for $k=2$ in Section~\ref{sec5}. The paper concludes in Section~\ref{sec6} with a summary of the main results, numerical comparisons, and directions for future research.

\section{background and notation}
\label{sec2}
This section reviews the basic notions of convolutional codes and the distance criteria used in the sequel. Throughout, $Q$ denotes a prime power and $D$ the delay indeterminate. We use $\mathbb N_0=\{0,1,2,\ldots\}$ and $[n]=\{1,\ldots,n\}$. Input vectors and codewords are written as row vectors.

An $(n,k)_Q$ convolutional code is an $\mathbb F_Q[D]$-submodule $\mathcal C\subseteq \mathbb F_Q[D]^n$ of rank $k$, where $1\le k<n$. A polynomial matrix $G(D)\in\mathbb F_Q[D]^{k\times n}$ is a generator matrix of $\mathcal C$ if its rows form an $\mathbb F_Q[D]$-basis of $\mathcal C$; thus
\[
\mathcal C= \{\mathbf u(D)G(D): \mathbf u(D)\in\mathbb F_Q[D]^k\}.
\]
The rate of $\mathcal C$ is $k/n$. A generator matrix is called \emph{basic} if it admits a polynomial right inverse, that is, there exists $R(D)\in\mathbb F_Q[D]^{n\times k}$ such that $G(D)R(D)=I_k$.

For a code admitting a basic generator matrix, there exists a matrix $H(D)\in\mathbb F_Q[D]^{(n-k)\times n}$ such that
\[
\mathcal C= \{\mathbf c(D)\in\mathbb F_Q[D]^n: H(D)\mathbf c(D)^{\mathsf T}=0\}.
\]
The matrix $H(D)$ is called a parity-check matrix of $\mathcal C$, and $G(D)H(D)^{\mathsf T}=0$.

For $G(D)=(g_{ij}(D))$, the degree of its $i$th row is
\[
\nu_i=\max_{1\le j\le n}\deg g_{ij}(D).
\]
The matrix $G(D)$ is called \emph{reduced}, or \emph{row-reduced}, if the sum of its row degrees is minimal among all generator matrices of $\mathcal C$. For a reduced generator matrix, the \emph{degree} and \emph{memory} of $\mathcal C$ are defined, respectively, by
\[
\delta=\sum_{i=1}^k\nu_i, \qquad \mu=\max_{1\le i\le k}\nu_i.
\]
These parameters do not depend on the choice of reduced generator matrix~\cite{forney1970convolutional}. A convolutional code of length $n$, dimension $k$, and degree $\delta$ over $\mathbb F_Q$ is denoted by an $(n,k,\delta)_Q$ convolutional code. The following criterion characterizes row-reducedness in terms of the leading coefficient matrix.

\begin{lemma}[\cite{forney1970convolutional}]
\label{lem:row-reduced-criterion}
Let $G(D)=(g_{ij}(D))\in\mathbb F_Q[D]^{k\times n}$ be a generator matrix with row degrees $\nu_1,\ldots,\nu_k$. Form $\widehat G=(\widehat g_{ij})\in\mathbb F_Q^{k\times n}$ by taking $\widehat g_{ij}$ to be the coefficient of $D^{\nu_i}$ in $g_{ij}(D)$. Then $G(D)$ is row-reduced if and only if $\operatorname{rank}(\widehat G)=k$.
\end{lemma}

For the distance notions below, we take $G(D)$ to be a basic and row-reduced generator matrix and $H(D)$ to be a basic parity-check matrix.

For a polynomial vector $\mathbf c(D)=\sum_{t\ge0}\mathbf c_tD^t$, we define its Hamming weight as $\operatorname{wt}(\mathbf c(D)) =\sum_{t\ge0}\operatorname{wt}_H(\mathbf c_t)$, where $\operatorname{wt}_H$ denotes the Hamming weight. The \emph{free distance} of $\mathcal C$ is
\[
d_{\mathrm{free}}(\mathcal C) =\min_{\mathbf c(D)\in\mathcal C\setminus\{0\}} \operatorname{wt}(\mathbf c(D)).
\]
The free distance of $\mathcal C$ is bounded above by
the generalized Singleton bound~\cite{rosenthal1999maximum}
\[
d_{\mathrm{free}}(\mathcal C) \le (n-k)\left(\left\lfloor\frac{\delta}{k}\right\rfloor+1\right) +\delta+1.
\]
A convolutional code attaining this bound is called an \emph{MDS convolutional code}.

To describe the column distances, we write the generator and parity-check matrices in polynomial form as $G(D)=\sum_{i\ge0}G_iD^i$ and $H(D)=\sum_{i\ge0}H_iD^i$, respectively. Only finitely many of their coefficient matrices are nonzero. For each $j\in\mathbb N_0$, define the \emph{$j$th truncated sliding generator matrix} by
\[
G_j^c= \begin{pmatrix} G_0&G_1&\cdots&G_j\\ 0&G_0&\cdots&G_{j-1}\\ \vdots&\vdots&\ddots&\vdots\\ 0&\cdots&0&G_0 \end{pmatrix},
\]
and the corresponding \emph{truncated sliding parity-check matrix} by
\[
H_j^c= \begin{pmatrix} H_0&0&\cdots&0\\ H_1&H_0&\cdots&\vdots\\ \vdots&\vdots&\ddots&0\\ H_j&H_{j-1}&\cdots&H_0 \end{pmatrix}.
\]
The matrices $G_j^c$ and $H_j^c$ have dimensions $k(j+1)\times n(j+1)$ and $(n-k)(j+1)\times n(j+1)$, respectively. Coefficient matrices beyond the degrees of $G(D)$ and $H(D)$ are understood to be zero.

Writing $\mathbf u(D)=\sum_{t\ge0}\mathbf u_tD^t$, if $\mathbf c(D)=\mathbf u(D)G(D)$, then $(\mathbf c_0,\ldots,\mathbf c_j) = (\mathbf u_0,\ldots,\mathbf u_j)G_j^c$. The $j$th \emph{column distance} is defined by
\[
\begin{aligned}
d_j^c(\mathcal C)=\min\bigl\{ \operatorname{wt}_H\bigl( (\mathbf u_0,\ldots,\mathbf u_j)G_j^c \bigr):\mathbf u_0,\ldots,\mathbf u_j\in\mathbb F_Q^k,\; \mathbf u_0\ne0 \bigr\}.
\end{aligned}
\]
Equivalently, $d_j^c(\mathcal C)$ is the minimum Hamming weight among all vectors $\mathbf v=(\mathbf v_0,\ldots,\mathbf v_j)$, with $\mathbf v_i\in\mathbb F_Q^n$, satisfying $H_j^c\mathbf v^{\mathsf T}=0,  \mathbf v_0\ne0$. The column distances depend only on $\mathcal C$, form a nondecreasing sequence, and converge to $d_{\mathrm{free}}(\mathcal C)$~\cite{gluesing2006strongly}.

For every $j\in\mathbb N_0$, the column distance satisfies $d_j^c(\mathcal C)\le(n-k)(j+1)+1$. Moreover, equality at an index $j$ implies equality at every earlier index~\cite[Proposition~2.2 and Corollary~2.3]{gluesing2006strongly}. Together with the generalized Singleton bound, this shows that the column-distance bound can be attained only for $j\le L$, where
\[
L=\left\lfloor\frac{\delta}{k}\right\rfloor +\left\lfloor\frac{\delta}{n-k}\right\rfloor.
\]
The code $\mathcal C$ is said to have a \emph{maximum distance profile} (MDP) if $d_L^c(\mathcal C)=(n-k)(L+1)+1$. Equivalently, an MDP code attains the column-distance bound for every $0\le j\le L$. The following characterization expresses the optimality of column distances in terms of minors of the truncated sliding matrices.

\begin{lemma}[{\cite[Theorem~2.4]{gluesing2006strongly}}]
\label{lem:2.2}
Let $\mathcal C$ be an $(n,k,\delta)_Q$ convolutional code with a basic and row-reduced generator matrix $G(D)$ and a basic parity-check matrix $H(D)$. For any $j\in\mathbb N_0$, the following statements are equivalent.
\begin{enumerate}
\item[(i)]
$d_j^c(\mathcal C)=(n-k)(j+1)+1$.

\item[(ii)]
Every $k(j+1)\times k(j+1)$ submatrix of $G_j^c$ formed by columns with indices $t_1<\cdots<t_{k(j+1)}$ satisfying $t_{ki+1}\ge ni+1$ for $i=1,\ldots,j$ is nonsingular.

\item[(iii)]
Every $(n-k)(j+1)\times(n-k)(j+1)$ submatrix of $H_j^c$ formed by columns with indices $t_1<\cdots<t_{(n-k)(j+1)}$ satisfying $t_{(n-k)i}\le ni$ for $i=1,\ldots,j$ is nonsingular.
\end{enumerate}
\end{lemma}

The results in this paper concern $(n,k,k)_Q$ codes with $k\ge2$ and $n>2k$, for which $L=1$. For a basic and row-reduced generator matrix $G(D)=\sum_{i\ge0}G_iD^i$, the first truncated sliding generator matrix is
\[
G_1^c= \begin{pmatrix}
G_0 & G_1\\ 0   & G_0
\end{pmatrix}.
\]
By Lemma~\ref{lem:2.2}, the MDP property is equivalent to every $2k\times2k$ minor of $G_1^c$ formed using at most $k$ of its first $n$ columns being nonzero. When this condition holds, the first two column distances are $d_0^c(\mathcal C)=n-k+1$ and $d_1^c(\mathcal C)=2(n-k)+1$.

Every $(n,k,k)_Q$ MDP convolutional code with $n>2k$ necessarily has memory~1. Indeed, a row of degree zero in a reduced generator matrix would give a nonzero constant codeword and hence $d_1^c(\mathcal C)\le n$, contradicting $d_1^c(\mathcal C)=2(n-k)+1>n$. Thus all row degrees are at least~$1$; since their sum is $\delta=k$, they all equal~$1$.

\section{An explicit Construction over Small Fields}
\label{sec3}
In this section, we present an explicit construction of MDP convolutional codes over small finite fields of odd characteristic. We first describe the construction and then establish the MDP property of the resulting codes. Finally, we give a construction algorithm, provide illustrative examples, and discuss the required field sizes.

\subsection{Construction}
\label{subsec:construction}
Fix integers $k\ge2$ and $n>2k$, and let $q\ge2n-1$ be an odd prime power. Set $e=\lceil k/2\rceil$, $K=2e$, and $E=\mathbb F_{q^e}$. Thus $K\in\{k,k+1\}$. 

Let $\chi_q$ and $\chi_E$ denote the quadratic characters of $\mathbb F_q$ and $E$, respectively, extended to zero by $\chi_q(0)=\chi_E(0)=0$.

\begin{lemma}
\label{lem:beta-existence}
There exists an element $\beta\in E$ such that
\[
[\mathbb F_q(\beta):\mathbb F_q]=e, \qquad \chi_E(\beta)=\chi_E(1-\beta)=-1.
\]
\end{lemma}

\begin{proof}
Since $q\ge2n-1>4k-1\ge4e$, we have $q>4e$. The number of elements $b\in E$ satisfying $\chi_E(b)=\chi_E(1-b)=-1$ is
\[
\frac14\sum_{b\in E\setminus\{0,1\}} (1-\chi_E(b))(1-\chi_E(1-b)) = \frac{q^e-\chi_E(-1)}4,
\]
where the equality follows from the quadratic character-sum
identity \cite[Theorem~5.48]{lidl1997finite}
\[
\sum_{b\in E}\chi_E(b(1-b))=-\chi_E(-1).
\]
For $e=1$, this number is positive, proving the assertion.

Suppose that $e\ge2$. The union of the proper subfields of $E$ containing $\mathbb F_q$ has at most
\[
\sum_{\substack{i\mid e\\ i<e}}q^i \le (e-1)q^{e/2} < \frac{q^e-1}{4}
\]
elements; the last inequality follows from $q^{e/2}\ge q>4e$. Thus some element satisfying both nonsquare conditions lies in none of these subfields and consequently has degree $e$ over $\mathbb F_q$.
\end{proof}

Fix an element $\beta$ as in Lemma~\ref{lem:beta-existence}, and let $f(Y)\in\mathbb F_q[Y]$ be its monic minimal polynomial over $\mathbb F_q$. Then $\deg f=e$ and $E=\mathbb F_q(\beta)\cong\mathbb F_q[Y]/(f(Y))$, where the residue class of $Y$ corresponds to $\beta$.

Choose $\theta$ in an algebraic closure of $E$ such that $\theta^2=\beta$, and put $K_0=E(\theta)$. Since $\beta$ is a nonsquare in $E$, we have $[K_0:E]=2$. Moreover, $E=\mathbb F_q(\theta^2)$, so $K_0=\mathbb F_q(\theta)$ and $[K_0:\mathbb F_q] = [K_0:E]\,[E:\mathbb F_q] = 2e=K$.

Define $p(X)=f(X^2)$. Since $p(\theta)=0$ and $\deg p=K$, the polynomial $p$ is the minimal polynomial of $\theta$ over $\mathbb F_q$. In particular, $p$ is irreducible over $\mathbb F_q$, and we identify $K_0 \cong\mathbb F_q[X]/(p(X)) \cong\mathbb F_{q^K}$, with the residue class of $X$ corresponding to $\theta$. Under these identifications, the inclusion $E\hookrightarrow K_0$ maps the residue class of $Y$ modulo $f(Y)$ to the square of the residue class of $X$ modulo $p(X)$.

For $0\le j\le e-1$, set $\beta_j=\beta^{q^j},  p_j(X)=X^2-\beta_j$. The elements $\beta_0,\ldots,\beta_{e-1}$ are distinct because $\beta$ has degree $e$ over $\mathbb F_q$, and they are all nonsquares in $E$ because the Frobenius automorphism preserves nonsquares. Hence the polynomials $p_0,\ldots,p_{e-1}$ are pairwise distinct irreducible quadratics over $E$, and
\[
p(X)=f(X^2) =\prod_{j=0}^{e-1}(X^2-\beta_j) =\prod_{j=0}^{e-1}p_j(X).
\]
In particular, $p(x)\ne0 ~\text{for every }x\in\mathbb F_q$.

Choose a primitive element $c\in\mathbb F_q^*$ and set $\rho=c^2$. The multiplicative order of $\rho$ is $(q-1)/2>e$; in particular, $\rho$ is a square in $\mathbb F_q^*$ and $\rho^e\ne1$.

Let $\tau(Y)\in E[Y]$ be the unique polynomial of degree less than $e$ satisfying $\tau(\beta_j)=\rho^j,  0\le j\le e-1$. Explicitly, Lagrange interpolation gives
\[
\tau(Y)= \sum_{j=0}^{e-1} \rho^j \frac{f(Y)} {(Y-\beta_j)f'(\beta_j)}.
\]
Here $f'(\beta_j)\ne0$ because the roots of $f$ are distinct. Define $\Lambda(X)=(X-1)\tau(X^2)\in E[X]$. Then $\deg\Lambda\le K-1$.

For $\varepsilon\in\{1,-1\}$, define $\Omega_\varepsilon = \{x\in\mathbb F_q:\chi_q(p(x))=\varepsilon\}$. The sets $\Omega_1$ and $\Omega_{-1}$ partition $\mathbb F_q$. Choose $\varepsilon\in\{1,-1\}$ such that $|\Omega_\varepsilon|\ge|\Omega_{-\varepsilon}|$. Then $|\Omega_\varepsilon|\ge\frac {q+1}{2}\ge n$. Choose $n$ distinct elements $x_1,\ldots,x_n\in\Omega_\varepsilon$ and set $\Omega=\{x_1,\ldots,x_n\}$. Thus $\chi_q(p(x_j))=\varepsilon, 1\le j\le n$.

For $w(X)\in E[X]$, let $\operatorname{rem}_p(w)$ denote the remainder of $w(X)$ upon division by $p(X)$. Equivalently, $\operatorname{rem}_p(w)$ is the unique polynomial of degree less than $K$ that is congruent to $w$ modulo $p$. For $0\le i\le k-1$, define $ T_i(X)=\operatorname{rem}_p\!\bigl(\Lambda(X)X^i\bigr)$.

Define $G_0,G_1\in E^{k\times n}$ by
\begin{equation}
\label{eq:generator-coefficients}
(G_0)_{i+1,j}=x_j^i, (G_1)_{i+1,j}=\frac{T_i(x_j)}{p(x_j)},
\end{equation}
for $0\le i\le k-1$ and $1\le j\le n$. All denominators in \eqref{eq:generator-coefficients} are nonzero since $x_j\in\mathbb F_q$ and $p$ has no roots in $\mathbb F_q$.

Finally, set $G(D)=G_0+G_1D\in E[D]^{k\times n}$, where $D$ denotes the delay indeterminate. The corresponding first truncated sliding generator matrix is $G_1^c= \begin{pmatrix} G_0&G_1\\ 0&G_0 \end{pmatrix}$. The following theorem establishes the parameters and the MDP property of the encoder constructed above.

\begin{theorem}
\label{thm:construction-mdp}
Let $G(D)=G_0+G_1D\in E[D]^{k\times n}$ be the polynomial matrix constructed above. Then $G(D)$ is basic and row-reduced, and the convolutional code $\mathcal C = \{u(D)G(D):u(D)\in E[D]^k\}$ has degree $k$ and memory $1$. Moreover, its first two column distances satisfy $d_0^c(\mathcal C)=n-k+1,  d_1^c(\mathcal C)=2(n-k)+1$. Consequently, $\mathcal C$ is an $(n,k,\delta=k)_{q^e}$ MDP convolutional code.
\end{theorem}

\subsection{The MDP Property}

In this subsection, we prove that the polynomial matrix constructed above is basic and row-reduced and generates an MDP convolutional code of degree $k$ and memory $1$. The proof is based on the nonvanishing of the full-size minors of $G_1^c$ that are not forced to vanish by its block structure. We first describe the quotient algebra associated with $p(X)$ and establish some identities satisfied by $\Lambda(X)$.

To prove Theorem~\ref{thm:construction-mdp}, consider the $E$-algebra $\mathcal A=E[X]/(p(X))$. We identify $E$ with its image in $\mathcal A$ under the embedding that sends each element of $E$ to the residue class of the corresponding constant polynomial. Let $a=X+(p(X))\in\mathcal A$. For any polynomial $w(X)=\sum_i w_iX^i\in E[X]$, we write \[w(a)=\sum_i w_i a^i=w(X)+(p(X))\in\mathcal A.\] Thus $w(a)$ denotes the image of $w(X)$ under the canonical quotient map $E[X]\to\mathcal A$. In particular, define $\lambda=\Lambda(a)=\Lambda(X)+(p(X))\in\mathcal A$.

For each $0\le j\le e-1$, put $\mathcal A_j=E[X]/(p_j(X))$, and let $a_j\in\mathcal A_j$ denote the residue class of $X$. The natural projection onto the $j$th factor is
\[
    \pi_j:\mathcal A\longrightarrow\mathcal A_j, \quad \pi_j\big(w(a)\big)=w(a_j), \quad w(X)\in E[X].
\]
Since $p=\prod_{j=0}^{e-1}p_j$ and the factors are pairwise coprime, the Chinese remainder theorem gives an $E$-algebra isomorphism
\[
    \mathcal A\xrightarrow{\sim} \prod_{j=0}^{e-1}\mathcal A_j, \quad z\longmapsto \bigl(\pi_0(z),\ldots,\pi_{e-1}(z)\bigr).
\]
Each $\mathcal A_j$ is a quadratic extension of $E$. Set $\lambda_j=\pi_j(\lambda)=\Lambda(a_j) \in \mathcal A_j,  0\le j\le e-1$. Under the above isomorphism, $\lambda$ corresponds to $(\lambda_0,\ldots,\lambda_{e-1})$.

Let $\sigma$ denote the $q$-Frobenius automorphism of $E$. For a polynomial $w(X)=\sum_i w_iX^i\in E[X]$, we have $w^\sigma(X)=\sum_i w_i^qX^i$. Thus, $\sigma$ acts on the coefficients and fixes the indeterminate $X$. Since $p(X)\in\mathbb F_q[X]$, we have $p^\sigma=p$. Hence $\sigma$ induces an automorphism of $\mathcal A$, also denoted by $\sigma$, satisfying $\bigl(w(a)\bigr)^\sigma=w^\sigma(a),  a^\sigma=a, \sigma^e=\operatorname{id}_{\mathcal A}$. We use cyclic indexing modulo $e$ for the families $(\beta_j)$ and $(p_j)$. With this convention, $\beta_j^q=\beta_{j+1}, p_j^\sigma=p_{j+1},  0\le j\le e-1$. In particular, $\beta_{-1}=\beta_{e-1}$ and $p_e=p_0$.

Since $p$ is the minimal polynomial of $\theta$ over $\mathbb F_q$ and $p(a)=0$, the assignment $\theta\mapsto a$ defines an $\mathbb F_q$-algebra embedding
\[
\iota:K_0=\mathbb F_q(\theta)\hookrightarrow\mathcal A, \quad \iota\bigl(w(\theta)\bigr)=w(a), \quad w(X)\in\mathbb F_q[X].
\]
We continue to identify $E$ with its scalar image in $\mathcal A$, but retain the notation $\iota(g)$ for the image of $g\in K_0$ under the above embedding. For $e>1$, the restriction of $\iota$ to $E\subseteq K_0$ does not coincide with the scalar embedding $E\hookrightarrow\mathcal A$; in particular, $\iota(\beta)=a^2\ne\beta$ in $\mathcal A$, where $\beta$ on the right denotes its scalar image.

Since $\sigma$ fixes $a$ and every element of $\mathbb F_q$, it fixes $\iota(K_0)$ pointwise. Hence $\iota(g)^\sigma=\iota(g) ~\text{for every }g\in K_0$. Moreover, for every $g\in K_0^*$, the element $\iota(g)$ is a unit of $\mathcal A$, with $\iota(g)^{-1}=\iota(g^{-1})$.

Since $p_0(X)=X^2-\beta$ is the minimal polynomial of $\theta$ over $E$ and $K_0=E(\theta)$, evaluation at $\theta$ induces an $E$-algebra isomorphism
\[
\varphi_0:\mathcal A_0\xrightarrow{\sim}K_0, \qquad \varphi_0\bigl(w(a_0)\bigr)=w(\theta), \quad w(X)\in E[X].
\]
For every $g\in K_0$, write $g=w(\theta)$ with $w(X)\in\mathbb F_q[X]$. Then
\[
\varphi_0\bigl(\pi_0(\iota(g))\bigr) =\varphi_0\bigl(w(a_0)\bigr) =w(\theta)=g.
\]

The following lemma gives the Frobenius congruences satisfied by $\Lambda(X)$ and establishes the invertibility of $\lambda=\Lambda(a)$.

\begin{lemma}\label{lem:lambda-frobenius}
We have $\gcd(\Lambda,p)=1$, and hence $\lambda$ is a unit of $\mathcal A$. Moreover,
\[
\begin{aligned}
\pi_j(\lambda^\sigma)
&=\rho^{-1}\lambda_j \quad\text{in }\mathcal A_j,\quad 1\le j\le e-1,\\
\pi_0(\lambda^\sigma)
&=\rho^{e-1}\lambda_0 \quad\text{in }\mathcal A_0.
\end{aligned}
\]
\end{lemma}

\begin{proof}
For every $0\le j\le e-1$, we have $a_j^2=\beta_j$ in $\mathcal A_j$. The interpolation conditions therefore give
\[
    \lambda_j =(a_j-1)\tau(a_j^2) =(a_j-1)\tau(\beta_j) =\rho^j(a_j-1).
\]
Since $\beta_j\ne1$, we have $a_j\ne1$. Thus $\lambda_j\ne0$ in the field $\mathcal A_j$ for every $j$. Consequently, no $p_j$ divides $\Lambda$, so $\gcd(\Lambda,p)=1$ and $\lambda$ is a unit of $\mathcal A$.

Since $\beta_j=\beta_{j-1}^q$ and $\rho\in\mathbb F_q$, we have $\tau^\sigma(\beta_j) =\tau(\beta_{j-1})^q =
    \begin{cases}
        \rho^{j-1},&1\le j\le e-1,\\
        \rho^{e-1},&j=0.
    \end{cases}$
Moreover, the coefficients of $X-1$ lie in $\mathbb F_q$, so $\Lambda^\sigma(X)=(X-1)\tau^\sigma(X^2)$. It follows that $\pi_j(\lambda^\sigma)  =\Lambda^\sigma(a_j)  =(a_j-1)\tau^\sigma(\beta_j)$. Combining this identity with $\lambda_j=\rho^j(a_j-1)$ gives the two asserted equalities.
\end{proof}

Thus, the element $\lambda^\sigma\lambda^{-1}\in\mathcal A$ has projections $\pi_j(\lambda^\sigma\lambda^{-1})  =
    \begin{cases}
        \rho^{e-1}, & j=0,\\
        \rho^{-1}, & 1\le j\le e-1.
    \end{cases}$
Since $\rho^e\ne1$, we have $\rho^{e-1}\ne\rho^{-1}$. This exceptional value on $\mathcal A_0$ will be used in the norm argument below.

We now combine the preceding Frobenius identities with the choice of evaluation points to show that every full-size minor of $G_1^c$ that is not forced to vanish by its block structure is nonzero. This is the key step in proving Theorem~\ref{thm:construction-mdp} and is established in the following lemma.

\begin{lemma}\label{lem:admissible-minors}
Let $G_0$ and $G_1$ be defined as in \eqref{eq:generator-coefficients}. For any subsets $S,J\subseteq\{1,\ldots,n\}$ satisfying $|S|=s\le k$ and $|J|=2k-s$, the $2k\times2k$ matrix
\[
Q_{S,J}= \begin{pmatrix} (G_0)_S & (G_1)_J\\ 0       & (G_0)_J \end{pmatrix}
\]
has full rank, where $(G_i)_T$ denotes the submatrix of $G_i$ consisting of the columns indexed by $T$.
\end{lemma}

\begin{proof}
Suppose, for a contradiction, that $Q_{S,J}$ is singular. Then there exist vectors $\mathbf u=(u_0,\ldots,u_{k-1})$ and $\mathbf v=(v_0,\ldots,v_{k-1})$ in $E^k$, not both zero, such that $(\mathbf u,\mathbf v)Q_{S,J}=0$. Associate to these vectors the polynomials $u(X)=\sum_{i=0}^{k-1}u_iX^i$ and $v(X)=\sum_{i=0}^{k-1}v_iX^i$, and define $h(X)=\operatorname{rem}_p\bigl(\Lambda(X)u(X)\bigr) +p(X)v(X)$.

The first block of the relation $(\mathbf u,\mathbf v)Q_{S,J}=0$ gives $u(x_i)=0$ for every $i\in S$. For every $j\in J$, the second block gives
\[
\begin{aligned}
0=\sum_{i=0}^{k-1}u_i\frac{T_i(x_j)}{p(x_j)}+v(x_j)=\frac{\operatorname{rem}_p(\Lambda u)(x_j)+p(x_j)v(x_j)}{p(x_j)}=\frac{h(x_j)}{p(x_j)},
\end{aligned}
\]
where the second equality follows from the $E$-linearity
of $\operatorname{rem}_p$.
Since $p(x_j)\ne0$, we obtain $h(x_j)=0$ for every $j\in J$.

We first verify that $u$ and $h$ are nonzero. If $u=0$, then $h=pv$. Since $p(x_j)\ne0$ for every $j\in J$, the polynomial $v$ vanishes at the $|J|\ge k$ distinct evaluation points indexed by $J$. As $\deg v<k$, this gives $v=0$, a contradiction. Thus $u\ne0$. If $h=0$, reduction modulo $p$ yields $\lambda u(a)=0$ in $\mathcal{A}$. Since $\lambda$ is a unit of $\mathcal{A}$, we have $u(a)=0$, and hence $p$ divides $u$. This contradicts $u\ne0$ and $\deg u<k\le K=\deg p$. Therefore, $h\ne0$ as well.

Define $\pi_S(X)=\prod_{i\in S}(X-x_i)$ and $\pi_J(X)=\prod_{j\in J}(X-x_j)$, where an empty product is understood to be $1$. The vanishing conditions give $u=\pi_SF$ and $h=\pi_JH$ for some nonzero polynomials $F,H\in E[X]$. Since $\deg u\le k-1$, $\deg h\le K+k-1$, and $|S|+|J|=2k$, we obtain $\begin{aligned}
\deg F+\deg H =\deg u+\deg h-|S|-|J| \le K-2.
\end{aligned}$

Since $p$ has no roots in $\mathbb F_q$, we have $\theta\notin\mathbb F_q$. All roots of $\pi_S$ and $\pi_J$ lie in $\mathbb F_q$, so both $\pi_S(\theta)$ and $\pi_J(\theta)$ are nonzero. Thus $g=\frac{\pi_S(\theta)}{\pi_J(\theta)}\in K_0^*$ is well-defined. Since $\pi_S,\pi_J\in\mathbb F_q[X]$, the definition of $\iota$ gives $\iota\bigl(\pi_S(\theta)\bigr)=\pi_S(a), \iota\bigl(\pi_J(\theta)\bigr)=\pi_J(a)$. In particular, $\pi_J(a)$ is a unit of $\mathcal A$, and $\iota(g)=\pi_S(a)\pi_J(a)^{-1}$. 

By the definition of $h$, we have $h\equiv\Lambda u\pmod p$. Substituting $u=\pi_SF$ and $h=\pi_JH$ and passing to $\mathcal A$ yields $\pi_J(a)H(a)=\lambda\pi_S(a)F(a)$. Multiplying by $\pi_J(a)^{-1}$, we obtain
\begin{equation}\label{eq:minor-low-degree-relation}
\begin{gathered}
\lambda\,\iota(g)\,F(a)=H(a)~\text{in }\mathcal A,
\quad \deg F+\deg H\le K-2.
\end{gathered}
\end{equation}

We first show that $N_{K_0/\mathbb F_q}(g)$ is a nonzero square in $\mathbb F_q$. Since $p$ is the monic minimal polynomial of $\theta$ over $\mathbb F_q$ and has degree $K$, we have $p(X)=\prod_{i=0}^{K-1}(X-\theta^{q^i})$. Thus, for every $x\in\mathbb F_q$,
\[
\begin{aligned}
N_{K_0/\mathbb F_q}(\theta-x)
=\prod_{i=0}^{K-1}(\theta-x)^{q^i}
=\prod_{i=0}^{K-1}(\theta^{q^i}-x)
=(-1)^Kp(x)=p(x),
\end{aligned}
\]
where we used $x^{q^i}=x$ and the fact that $K=2e$ is even. 

By the multiplicativity of the norm, 
\[
N_{K_0/\mathbb F_q}(g) = \frac{\displaystyle\prod_{i\in S}p(x_i)}  {\displaystyle\prod_{j\in J}p(x_j)} \ne0.
\]
All evaluation points were chosen so that $\chi_q(p(x_i))=\varepsilon$, where
$\varepsilon\in\{1,-1\}$. Therefore,
\[
\begin{aligned}
\chi_q\!\left(N_{K_0/\mathbb F_q}(g)\right)
=
\frac{\displaystyle\prod_{i\in S}\chi_q(p(x_i))}
     {\displaystyle\prod_{j\in J}\chi_q(p(x_j))}
=\varepsilon^{|S|-|J|}
=\varepsilon^{2s-2k}=1.
\end{aligned}
\]
Thus $N_{K_0/\mathbb F_q}(g)\in\mathbb F_q^{*2}$.

We next show that $N_{K_0/\mathbb F_q}(g)$ is a nonsquare. Set $P(X)=\frac{p(X)}{p_0(X)}$, $W(X)=H(X)F^\sigma(X)-\rho H^\sigma(X)F(X)$. Since $\iota(g)^\sigma=\iota(g)$, applying the coefficient Frobenius automorphism $\sigma$ to \eqref{eq:minor-low-degree-relation} gives $H^\sigma(a)=\lambda^\sigma\iota(g)F^\sigma(a) ~\text{in }\mathcal A$.  
Combining this with \eqref{eq:minor-low-degree-relation}, we obtain
\[
\begin{aligned}
W(a) &=H(a)F^\sigma(a)-\rho H^\sigma(a)F(a)
=(\lambda-\rho\lambda^\sigma)\iota(g)F(a)F^\sigma(a).
\end{aligned}
\]

For every $1\le j\le e-1$, Lemma~\ref{lem:lambda-frobenius} gives $\pi_j(\lambda^\sigma)=\rho^{-1}\lambda_j$. Applying $\pi_j$ to the preceding identity therefore yields
\[
\begin{gathered}
W(a_j)=\pi_j\bigl(W(a)\bigr)
{}=\bigl(\lambda_j-\rho\pi_j(\lambda^\sigma)\bigr) \pi_j(\iota(g))F(a_j)F^\sigma(a_j)=0.
\end{gathered}
\]
Since $\mathcal A_j=E[X]/(p_j)$, the equality $W(a_j)=0$ means that $p_j$ divides $W$ in $E[X]$. As $p_1,\ldots,p_{e-1}$ are pairwise coprime, it follows that their product $P$ divides $W$. 

Moreover, the degree bound gives $\deg W\le\deg F+\deg H\le K-2=\deg P$. Thus, to conclude that $W$ is a nonzero scalar multiple of $P$, it remains to show that $W\ne0$.

Suppose, to the contrary, that $W=0$. By the definition of $W$, we then have $HF^\sigma=\rho H^\sigma F$ in $E[X]$. Since $F\ne0$, dividing by $FF^\sigma$ in the rational function field $E(X)$ yields $\frac{H}{F} =\rho\left(\frac{H}{F}\right)^\sigma$, where $\sigma$ is extended to $E(X)$ by $(U/V)^\sigma=U^\sigma/V^\sigma$. Since $\rho\in\mathbb F_q$ is fixed by $\sigma$ and $\sigma^e=\operatorname{id}_{E(X)}$, iterating this identity $e$ times gives $\frac{H}{F}=\rho^e\frac{H}{F}$. As $H/F\ne0$, this forces $\rho^e=1$, contrary to the choice of $\rho$. Therefore, $W\ne0$. Combining this with $P\mid W$ and $\deg W\le\deg P$, we conclude that
\[
HF^\sigma-\rho H^\sigma F=\omega P \quad\text{in }E[X]
\]
for some $\omega\in E^*$.

We now evaluate this polynomial identity at $\theta\in K_0$. Since $\theta^2=\beta$ and $\tau(\beta)=1$, we have $\Lambda(\theta)=(\theta-1)\tau(\beta)=\theta-1$. Moreover, Lemma~\ref{lem:lambda-frobenius} and the definition of $\varphi_0$ give $\begin{aligned} \Lambda^\sigma(\theta) =\varphi_0\bigl(\pi_0(\lambda^\sigma)\bigr) =\rho^{e-1}\varphi_0(\lambda_0)=\rho^{e-1}(\theta-1). \end{aligned}$ Also, $P(\theta) =\prod_{j=1}^{e-1}(\beta-\beta_j) =f'(\beta)\ne0$. Applying the $E$-algebra homomorphism $\varphi_0\circ\pi_0:\mathcal A\to K_0$ to \eqref{eq:minor-low-degree-relation} and its Frobenius transform, and using $\varphi_0(\pi_0(\iota(g)))=g$, we obtain
\[
\begin{aligned} H(\theta) &=\Lambda(\theta)gF(\theta) =(\theta-1)gF(\theta),\\ H^\sigma(\theta) &=\Lambda^\sigma(\theta)gF^\sigma(\theta) =\rho^{e-1}(\theta-1)gF^\sigma(\theta). \end{aligned}
\]
Substituting these expressions into $HF^\sigma-\rho H^\sigma F=\omega P$ at $X=\theta$ yields the following identity in $K_0$:
\begin{equation}\label{eq:3}
\begin{aligned}
\omega f'(\beta)
=H(\theta)F^\sigma(\theta)-\rho H^\sigma(\theta)F(\theta)
=(1-\rho^e)(\theta-1)gF(\theta)F^\sigma(\theta).
\end{aligned}
\end{equation}

Under the algebraic setup above, we claim that the relation and degree bound in \eqref{eq:minor-low-degree-relation} imply 
\begin{equation}
\label{eq:minor-square-norm-product} N_{K_0/\mathbb F_q} \!\left(F(\theta)F^\sigma(\theta)\right) \in\mathbb F_q^{*2}.
\end{equation}
To avoid interrupting the main argument, we defer the proof of this claim to Appendix~\ref{app:norm-square}.

For every $z\in E^*$, regarded here as an element of the subfield $E\subseteq K_0$, the tower property of the norm and $[K_0:E]=2$ give $N_{K_0/\mathbb F_q}(z) =N_{E/\mathbb F_q}(z^2) =N_{E/\mathbb F_q}(z)^2 \in\mathbb F_q^{*2}$. In particular, this applies to $\omega f'(\beta)$ and $1-\rho^e$, both of which are nonzero. On the other hand, the nontrivial $E$-automorphism of $K_0$ sends $\theta$ to $-\theta$, so $N_{K_0/E}(\theta-1) =(\theta-1)(-\theta-1) =1-\beta$. For $z\in E^*$, the quadratic characters satisfy $\chi_q\!\left(N_{E/\mathbb F_q}(z)\right) =z^{(q^e-1)/2} =\chi_E(z)$. Consequently,
\begingroup
\thickmuskip=3mu
\[
\chi_q\!\left(N_{K_0/\mathbb F_q}(\theta-1)\right) =\chi_q\!\left(N_{E/\mathbb F_q}(1-\beta)\right) =\chi_E(1-\beta)=-1.
\]
\endgroup
Taking the norm $N_{K_0/\mathbb F_q}$ of both sides of \eqref{eq:3} and then applying the quadratic character $\chi_q$, we obtain, by the preceding calculations together with \eqref{eq:minor-square-norm-product}, $\chi_q\!\left(N_{K_0/\mathbb F_q}(g)\right)=-1$. Thus $N_{K_0/\mathbb F_q}(g)$ is a nonzero nonsquare, contradicting the fact established above that it is a nonzero square. This contradiction rules out our initial assumption that $Q_{S,J}$ is singular. Hence $Q_{S,J}$ is nonsingular, as required.
\end{proof}

We can now complete the proof of Theorem~\ref{thm:construction-mdp} by combining Lemma~\ref{lem:admissible-minors} with the criteria in Lemmas~\ref{lem:row-reduced-criterion} and~\ref{lem:2.2}.

\begin{proof}[Proof of Theorem~\ref{thm:construction-mdp}]
We first verify that $G(D)$ is basic and row-reduced. Taking $S=\varnothing$ in Lemma~\ref{lem:admissible-minors} shows that every $2k$ columns of $\begin{pmatrix} G_1\\ G_0 \end{pmatrix}$ are linearly independent. Since $n>2k$, this matrix has row rank $2k$. Hence there exists a constant matrix $C\in E^{n\times k}$ such that $\begin{pmatrix} G_1\\ G_0 \end{pmatrix}C = \begin{pmatrix} 0\\ I_k \end{pmatrix}$. Equivalently, $G_1C=0$ and $G_0C=I_k$, so $G(D)C=(G_0+G_1D)C=I_k$. Thus $G(D)$ has a polynomial right inverse and is therefore basic.

The same full-row-rank property implies that $\operatorname{rank}(G_1)=k$. Consequently, every row of $G(D)=G_0+G_1D$ has degree $1$, and its leading-row coefficient matrix is $G_1$. By Lemma~\ref{lem:row-reduced-criterion}, $G(D)$ is row-reduced. It follows that the code $\mathcal C$ has degree $\delta=k$ and memory $1$.

Having established that $G(D)$ is basic and row-reduced, we apply Lemma~\ref{lem:2.2} over the field $E$ to determine the first two column distances. For $j=0$, the truncated sliding generator matrix is $G_0^c=G_0$. Since $G_0$ is a Vandermonde matrix with distinct evaluation points, all its $k\times k$ minors are nonzero. Lemma~\ref{lem:2.2} therefore gives $d_0^c(\mathcal C)=n-k+1$. For $j=1$, consider any $2k\times2k$ submatrix of $G_1^c$ formed by columns indexed by $1\le t_1<\cdots<t_{2k}\le2n, t_{k+1}\ge n+1$. The latter condition means that at most $k$ of the selected columns lie in the first block of $n$ columns. Let $S\subseteq\{1,\ldots,n\}$ index these columns, and let $J\subseteq\{1,\ldots,n\}$ consist of the indices of the selected columns in the second block after subtracting $n$. Then $|S|\le k$, $|J|=2k-|S|$, and the selected submatrix is precisely $Q_{S,J}$. By Lemma~\ref{lem:admissible-minors}, this matrix is nonsingular. Thus all the minors required by Lemma~\ref{lem:2.2} for $j=1$ are nonzero, and hence $d_1^c(\mathcal C)=2(n-k)+1$.

Finally, since $\delta=k$ and $n>2k$, we have
\[
L= \left\lfloor\frac{\delta}{k}\right\rfloor + \left\lfloor\frac{\delta}{n-k}\right\rfloor =1.
\]
The two column-distance equalities therefore show that $\mathcal C$ has the maximum distance profile. Since $|E|=q^e$, it is an $(n,k,k)_{q^e}$ MDP convolutional code, as claimed.
\end{proof}

\subsection{Construction Algorithm and Examples}
\label{subsec:algorithm-examples}

We summarize the construction of Subsection~\ref{subsec:construction} in Algorithm~\ref{alg:small-field-construction}. By Theorem~\ref{thm:construction-mdp}, the output generates an $(n,k,k)_{q^{\lceil k/2\rceil}}$ MDP convolutional code.

\begin{breakablealgorithm}
  {Construction of a small-field MDP generator matrix}
\label{alg:small-field-construction}

\noindent\textbf{Input:}
Integers $k\ge2$ and $n>2k$, and an odd prime power \mbox{$q\ge2n-1$}.\par
\noindent\textbf{Output:}
Matrices $G_0,G_1\in E^{k\times n}$ and $G(D)=G_0+G_1D$, where $E=\mathbb F_{q^{\lceil k/2\rceil}}$.\par

\begin{algorithmic}[1]
\State $e\gets\lceil k/2\rceil$, $K\gets2e$, $E\gets\mathbb F_{q^e}$
\State Choose $\beta\in E$ with $[\mathbb F_q(\beta):\mathbb F_q]=e$ and \mbox{$\chi_E(\beta)=\chi_E(1-\beta)=-1$}
\State $\beta_j\gets\beta^{q^j}$ for $j=0,\ldots,e-1$
\State $f(Y)\gets\prod_{j=0}^{e-1}(Y-\beta_j)$, $p(X)\gets f(X^2)$
\State Choose a primitive element $c\in\mathbb F_q^*$ and set $\rho\gets c^2$
\State Interpolate $\tau(Y)\in E[Y]$ of degree less than $e$ with $\tau(\beta_j)=\rho^j$ for $j=0,\ldots,e-1$
\State $\Lambda(X)\gets(X-1)\tau(X^2)$
\State $\Omega_\eta\gets \{x\in\mathbb F_q:\chi_q(p(x))=\eta\}$ for $\eta\in\{1,-1\}$
\State Choose $\varepsilon\in\{1,-1\}$ with $|\Omega_\varepsilon|\ge|\Omega_{-\varepsilon}|$
\State Choose distinct $x_1,\ldots,x_n\in\Omega_\varepsilon$
\For{$i\gets0$ \textbf{to} $k-1$}
    \State $T_i(X)\gets \operatorname{rem}_p\!\bigl(\Lambda(X)X^i\bigr)$
    \For{$j\gets1$ \textbf{to} $n$}
        \State $(G_0)_{i+1,j}\gets x_j^i$, $(G_1)_{i+1,j}\gets T_i(x_j)/p(x_j)$
    \EndFor
\EndFor
\State \Return $G_0$, $G_1$, and $G(D)=G_0+G_1D$
\end{algorithmic}
\end{breakablealgorithm}

The following examples illustrate the construction for $k=2$ and $k=4$. The first treats the case $e=1$, while the second exhibits the interpolation step for $e=2$.

\begin{example}[$k=2$]
\label{ex:construction-k2}
\normalfont
Let $n=5$ and $q=9$, so that $e=1$ and $K=2$. Work over $E=\mathbb F_9=\mathbb F_3(z)$, where $z^2=z+1$. Choose $\beta=c=z$, so that $\rho=c^2=z+1$. Since $z^4=(1-z)^4=-1$, both $\beta$ and $1-\beta$ are nonsquares in $E$, and $c$ is primitive. Since $e=1$, the interpolation polynomial is $\tau(Y)=1$, and hence $f(Y)=Y-z, p(X)=X^2-z, \Lambda(X)=X-1$. The required remainders are $T_0(X)=X-1, T_1(X)=z-X$.

Here $\Omega_{-1}=\{0,1,-1,z-1,1-z\}$. Taking these elements as $x_1,\ldots,x_5$ in the order listed gives the matrices
\begingroup
\setlength{\arraycolsep}{4pt}
\[
\begin{aligned}
G_0= \begin{pmatrix} 1&1&1&1&1\\ 0&1&-1&z-1&1-z \end{pmatrix},\quad
G_1= \begin{pmatrix} z-1&0&-z&1-z&-1-z\\ -1&-1&z-1&z&z-1 \end{pmatrix}.
\end{aligned}
\]
\endgroup
By Theorem~\ref{thm:construction-mdp}, the matrix $G(D)=G_0+G_1D$ generates a $(5,2,2)_9$ MDP convolutional code, with $d_0^c=4$ and $d_1^c=7$.
\end{example}

\begin{remark}
\label{rem:construction-k2-optimality}
\normalfont
Luo et al.~\cite[Example~2]{luo2023construction} construct a $(5,2,2)$ MDP convolutional code over $\mathbb F_{64}$, while Example~\ref{ex:construction-k2} gives a code with the same parameters over $\mathbb F_9$. Theorem~\ref{thm:dimension-two-lower-bound} in Section~\ref{sec5} will show that $9$ is the minimum possible field size for these parameters.
\end{remark}

\begin{example}[$k=4$]
\label{ex:construction-k4}
\normalfont
Let $n=9$ and $q=17$, so that $e=2$ and $K=4$. Work over $E=\mathbb F_{17}(z)$, where $z^2=6$. Since $6$ is a nonsquare in $\mathbb F_{17}$, we have $|E|=17^2=289$. All coefficients below are reduced modulo $17$. Choose $\beta=z$. Then $\beta^{17}=-z, \beta^{144}=(1-\beta)^{144}=-1$.
Thus $\beta$ has degree $2$ over $\mathbb F_{17}$, and both $\beta$ and $1-\beta$ are nonsquares in $E$. Its conjugates are $\beta_0=z$ and $\beta_1=-z$, giving $f(Y)=(Y-z)(Y+z)=Y^2+11, p(X)=X^4+11$.

Choose the primitive element $c=3$ of $\mathbb F_{17}$, so that $\rho=9$. The conditions $\tau(z)=1$ and $\tau(-z)=9$ yield $\tau(Y)=5zY+5, \Lambda(X)=(X-1)(5zX^2+5)$.
In this case, $\Omega_{-1} =\{0,1,2,3,4,5,8,9,12,13,14,15,16\}$.
Taking the first nine elements in the order listed as $x_1,\ldots,x_9$ gives
\[
G_0=
\begin{pmatrix}
1&1&1&1&1&1&1&1&1\\
0&1&2&3&4&5&8&9&12\\
0&1&4&9&16&8&13&13&8\\
0&1&8&10&13&6&2&15&11
\end{pmatrix}.
\]

To give $G_1$ in a compact form, write $\bigl(T_0(X),T_1(X),T_2(X),T_3(X)\bigr)^{\mathsf T}=M\bigl(1,X,X^2,X^3\bigr)^{\mathsf T}$.
Reduction modulo $p$, using $X^4\equiv6\pmod p$, gives
\[
M=\begin{pmatrix}
12&5&12z&5z\\
13z&12&5&12z\\
4z&13z&12&5\\
13&4z&13z&12
\end{pmatrix}.
\]
The values $p(x_j)^{-1}$ give the diagonal matrix $\Delta =\operatorname{diag}(14,10,12,5,10,5,12,12,5)$. Consequently,
\[
G_1=MG_0\Delta.
\]
Indeed, the $(i+1,j)$ entry of $MG_0$ is $T_i(x_j)$ for $0\le i\le3$ and $1\le j\le9$. Right multiplication by $\Delta$ divides the $j$th column by $p(x_j)$. By Theorem~\ref{thm:construction-mdp}, the resulting matrix $G(D)=G_0+G_1D$ generates a $(9,4,4)_{289}$ MDP convolutional code, with $d_0^c=6$ and $d_1^c=11$.
\end{example}

\begin{remark}[Field size]
\label{rem:construction-field-size}
Theorem~\ref{thm:construction-mdp} constructs an $(n,k,k)$ MDP convolutional code over $E=\mathbb F_{q^{\lceil k/2\rceil}}$ for every odd prime power $q\ge2n-1$.

To express the field size in terms of $n$, choose $q$ to be the smallest power of $3$ not less than $2n-1$. Then $2n-1\le q<6n-3$, and the resulting alphabet size satisfies $Q=|E|=q^{\lceil k/2\rceil} <(6n)^{\lceil k/2\rceil}$. Consequently, for each fixed $k\ge2$, the construction can be carried out over fields of size $O_k(n^{\lceil k/2\rceil})$ as $n\to\infty$.

For a fixed code rate $R=k/n\in(0,1/2)$, we have $\delta=k=Rn$. Since $q=\Theta(n)$ and $\lceil k/2\rceil=k/2+O(1)$, the same choice of $q$ gives
\[
Q=2^{\frac{\delta}{2}\log_2 n+O(n)}.
\]

For a sharper estimate, consider a fixed-rate parameter sequence with $R=k/n\in(0,1/2)$, along which $n\to\infty$ and $2n-1$ is an odd prime power. For these block lengths, we can choose $q=2n-1$ in Theorem~\ref{thm:construction-mdp}. Consequently, $Q=(2n-1)^{\lceil k/2\rceil}$. Moreover, since $k=Rn$, we have
\[
\frac{Q}{(2n)^{\lceil k/2\rceil}} = \left(1-\frac{1}{2n}\right)^{\lceil k/2\rceil} \longrightarrow e^{-R/4}.
\]
Hence, along this parameter sequence,
\[
Q=\Theta\left(2^{\lceil k/2\rceil\log_2(2n)} \right).
\]
\end{remark}

\section{Lower Bounds on the Field Size}
\label{sec4}

In this section, we derive lower bounds on the field size required for $(n,k,k)_Q$ MDP convolutional codes of memory $1$. Throughout this section, let $k\ge2$ and $n>2k$, and let $Q$ be an arbitrary prime power. We first translate the nonvanishing conditions on admissible minors into a nonincidence condition between projective points and hyperplanes. By counting incidences in the ambient projective space and incorporating the known incidence counts at the original column points, we establish general field-size lower bounds. We then derive additional necessary conditions on $Q$ by passing to lower-dimensional quotient spaces. Finally, we examine the asymptotic behavior of the resulting bounds for fixed dimensions and fixed code rates.

\subsection{Projective Configurations from Admissible Minors}
\label{subsec4.1}

Lemma~\ref{lem:2.2} implies that every $(n,k,k)_Q$ MDP convolutional code of memory $1$ admits a first truncated sliding generator matrix $G_1^c=\left(\begin{smallmatrix} G_0&G_1\\0&G_0 \end{smallmatrix}\right)$ such that every full-size minor formed using at most $k$ of its first $n$ columns is nonzero. The arguments below rely on this nonvanishing condition but do not require the two diagonal blocks to coincide. We therefore consider the more general block matrix
\[
\mathcal M= \begin{pmatrix} A&B\\ 0&C \end{pmatrix}, \qquad A,B,C\in\mathbb F_Q^{k\times n}.
\]
We say that $\mathcal M$ has the \emph{admissible-minor property} if, for all $S,J\subseteq[n]$ with $|S|\le k$ and $|J|=2k-|S|$, \begin{equation}\label{eq:iv-admissible-minors} \det \begin{pmatrix} A_S&B_J\\ 0&C_J \end{pmatrix} \ne0. \end{equation} The original MDP setting is recovered by taking $A=C=G_0$ and $B=G_1$.

Assume henceforth that $\mathcal M$ satisfies \eqref{eq:iv-admissible-minors}. Taking $|S|=k$ gives $\det(A_S)\det(C_J)\ne0$ for every pair of $k$-subsets $S,J\subseteq[n]$. Thus every $k$ columns of $A$, and every $k$ columns of $C$, are linearly independent. Taking $S=\varnothing$ shows that every $2k$ columns of $Y=\left(\begin{smallmatrix}B\\C\end{smallmatrix}\right)$ are linearly independent. Consequently, every set of at most $2k$ columns of $Y$ is also independent, since it can be extended to a set of $2k$ columns. 

We now associate projective points and hyperplanes with these matrices. The $i$th columns of $A,B,C$ are denoted by $A_i,B_i,C_i$, respectively. Each nonzero column vector $x\in\mathbb F_Q^k$ spans a one-dimensional subspace, denoted by $[x]$ and viewed as a point of $\operatorname{PG}(k-1,Q)$. Nonzero scalar multiples of $x$ therefore represent the same projective point. More generally, a nonzero subspace $U\subseteq\mathbb F_Q^k$ determines the set of projective points $\mathbb P(U)=\{[x]:x\in U\setminus\{0\}\}$.

Each $(k-1)$-subset $S\subseteq[n]$ determines a projective hyperplane $H_S=\mathbb P(\operatorname{span}A_S)$, since the columns of $A_S$ span a $(k-1)$-dimensional subspace of $\mathbb F_Q^k$. These hyperplanes form the family $\mathcal H=\{H_S:S\subseteq[n],\,|S|=k-1\}$. We also retain the original column points of $A$ and denote their set by $\mathcal R=\{[A_i]:i\in[n]\}$.

For each $(k+1)$-subset $J\subseteq[n]$, the matrix $C_J$ has rank $k$ and hence a one-dimensional kernel. Choose coefficients $c_{J,j}$, $j\in J$, not all zero, satisfying $\sum_{j\in J}c_{J,j}C_j=0$. Every coefficient is nonzero, since a zero coefficient would yield a nontrivial linear relation among at most $k$ columns of $C$. Extending these coefficients by zero outside $J$ gives a column vector $\mathbf c_J\in\mathbb F_Q^n$ satisfying $C\mathbf c_J=0$ and $\operatorname{supp}(\mathbf c_J)=J$. Applying the same coefficients to the corresponding columns of $B$, we define
\[
r_J=B\mathbf c_J =\sum_{j\in J}c_{J,j}B_j\in\mathbb F_Q^k.
\]
Since $\ker C_J$ is one-dimensional, any other choice of the nonzero relation multiplies both $\mathbf c_J$ and $r_J$ by the same nonzero scalar. Thus, provided that $r_J\ne0$, the projective point $[r_J]$ depends only on $J$. Related kernel-vector representations and restrictions to index sets containing a fixed subset appear in the field-size analysis of maximally recoverable codes~\cite{gopi2020maximally}. In the present setting, the admissible-minor property ensures that these points avoid every hyperplane generated by $k-1$ columns of $A$. The following lemma establishes this nonincidence property, the sizes of the two families, and the exact incidence counts at the original column points.

\begin{lemma}\label{lem:iv-projective-configuration}
Suppose that $\mathcal M$ satisfies \eqref{eq:iv-admissible-minors}. Fix two distinct indices $i_0,j_0\in[n]$. Then the following statements hold.
\begin{enumerate}
    \item[(i)]
    The hyperplanes $H_S$ are pairwise distinct as $S$ ranges over the $(k-1)$-subsets of $[n]$. Thus $\mathcal H$ consists of exactly $\binom{n}{k-1}$ hyperplanes.

    \item[(ii)]
    For every $(k+1)$-subset $J\subseteq[n]$, the vector $r_J$ is nonzero, and $[r_J]$ lies in no hyperplane of $\mathcal H$. The points $[r_J]$ indexed by the $(k+1)$-subsets containing $i_0$ and $j_0$ are pairwise distinct. Consequently, the set
    \[
    \mathcal P =\{[r_J]:\{i_0,j_0\}\subseteq J\subseteq[n],\ |J|=k+1\}
    \]
    contains exactly $\binom{n-2}{k-1}$ points.

    \item[(iii)]
    The points $[A_1],\ldots,[A_n]$ are pairwise distinct, so $|\mathcal R|=n$. Each point of $\mathcal R$ belongs to exactly $\binom{n-1}{k-2}$ hyperplanes in $\mathcal H$.
\end{enumerate}
In particular, $\mathcal P\cap\mathcal R=\varnothing$.
\end{lemma}

\begin{proof}
For (i), suppose that $H_S=H_{S'}$ for distinct $(k-1)$-subsets $S,S'\subseteq[n]$. Then the columns indexed by $S\cup S'$ all lie in the same $(k-1)$-dimensional vector subspace. Since $|S\cup S'|\ge k$, this contradicts the linear independence of every $k$ columns of $A$. Thus the hyperplanes are pairwise distinct, and $|\mathcal H|=\binom{n}{k-1}$.

For (ii), let $J\subseteq[n]$ be any $(k+1)$-subset. If $r_J=0$, then $Yc_J=0$. Since $c_J\ne0$ and $\operatorname{supp}(c_J)=J$, this is a nonzero linear relation among the $k+1$ columns of $Y$ indexed by $J$. As $k+1\le2k$, this contradicts the independence of every set of at most $2k$ columns of $Y$. Hence $r_J\ne0$.

We next show that $[r_J]$ lies in no hyperplane of $\mathcal H$. Suppose, to the contrary, that $[r_J]\in H_S$ for some $(k-1)$-subset $S\subseteq[n]$. Then $r_J\in\operatorname{span}A_S$, so there exists $v\in\mathbb F_Q^{k-1}$ such that $A_Sv=r_J=B_J(c_J|_J)$, where $c_J|_J$ denotes the restriction of $c_J$ to the coordinates indexed by $J$. Together with $C_J(c_J|_J)=0$, this gives
\[
\begin{pmatrix} A_S & B_J\\ 0   & C_J \end{pmatrix} \begin{pmatrix} -v\\ c_J|_J \end{pmatrix} =0.
\]
The coefficient vector is nonzero because $c_J|_J\ne0$. However, $|S|=k-1$ and $|J|=k+1$, so the admissible-minor property requires the displayed $2k\times2k$ matrix to be nonsingular. This contradiction shows that $[r_J]$ lies in no hyperplane of $\mathcal H$.

Now let $J,J'\subseteq[n]$ be distinct $(k+1)$-subsets containing the fixed pair $\{i_0,j_0\}$. Suppose that $[r_J]=[r_{J'}]$, so that $r_J=\alpha r_{J'}$ for some $\alpha\in\mathbb F_Q^{*}$. Together with $Cc_J=Cc_{J'}=0$, this gives $Y(c_J-\alpha c_{J'})=0$. The vector $c_J-\alpha c_{J'}$ is nonzero because $c_J$ and $c_{J'}$ have distinct supports. Its support is contained in $J\cup J'$, and $|J\cup J'|\le2(k+1)-2=2k$, since both subsets contain $i_0$ and $j_0$. This again contradicts the independence of every set of at most $2k$ columns of $Y$. Therefore the corresponding projective points are pairwise distinct. There are exactly $\binom{n-2}{k-1}$ such subsets $J$, obtained by adjoining $k-1$ indices to the fixed pair $\{i_0,j_0\}$. Hence $|\mathcal P|=\binom{n-2}{k-1}$.

For (iii), since $k\ge2$, every two columns of $A$ are linearly independent. In particular, its columns are nonzero and no two are scalar multiples of one another. Thus $[A_1],\ldots,[A_n]$ are pairwise distinct, and $|\mathcal R|=n$. Fix $i\in[n]$ and a $(k-1)$-subset $S\subseteq[n]$. If $i\in S$, then $[A_i]\in H_S$ by definition. Conversely, if $i\notin S$ and $[A_i]\in H_S$, then $A_i\in\operatorname{span}A_S$, making the $k$ columns indexed by $S\cup\{i\}$ linearly dependent. Therefore $[A_i]\in H_S$ if and only if $i\in S$. There are exactly $\binom{n-1}{k-2}$ such subsets $S$, and they determine distinct hyperplanes by (i). This proves (iii).

Finally, every point of $\mathcal R$ belongs to $\binom{n-1}{k-2}>0$ hyperplanes in $\mathcal H$, whereas no point of $\mathcal P$ belongs to any of them. Hence $\mathcal P\cap\mathcal R=\varnothing$.
\end{proof}

\subsection{Basic and Refined Field-Size Bounds}
\label{subsec:finite-parameter-bounds}

The preceding lemma establishes the sizes and nonincidence properties of the point and hyperplane families associated with $\mathcal M$. We now use incidence counting and the Cauchy-Schwarz inequality to derive a basic bound on $Q$. We then refine this bound using the exact incidence counts at the original column points $\mathcal R$. 

Set
\[
v=\sum_{i=0}^{k-1}Q^i,\qquad \eta=\sum_{i=0}^{k-2}Q^i,\qquad \xi=\sum_{i=0}^{k-3}Q^i,
\]
where $\xi=0$ when $k=2$. The space $\operatorname{PG}(k-1,Q)$ has $v$ points. Each hyperplane contains $\eta$ points, and two distinct hyperplanes have exactly $\xi$ common points. These counts follow because each one-dimensional subspace contains $Q-1$ nonzero vectors, and two distinct $(k-1)$-dimensional subspaces of $\mathbb F_Q^k$ intersect in dimension $k-2$. The definitions give $\eta-\xi=Q^{k-2}$ and $\eta^2=Q^{k-2}+\xi v$. 

For the incidence sums used below, put
\[
\begin{alignedat}{2}
S_0 &= \binom{n}{k-1}\eta,
&\qquad T_0 &= \binom{n}{k-1}Q^{k-2}+\binom{n}{k-1}^{2}\xi,\\[2pt]
S_1 &= S_0-n\binom{n-1}{k-2},
&\qquad T_1 &= T_0-n\binom{n-1}{k-2}^{2}.
\end{alignedat}
\]
\begin{theorem}\label{thm:iv-finite-bounds}
Suppose that $\mathcal M$ satisfies \eqref{eq:iv-admissible-minors}. Then
\begin{equation}\label{eq:iv-basic-finite}
\begin{aligned}
\binom{n}{k-1}+\binom{n-2}{k-1}
+ \binom{n}{k-1}\binom{n-2}{k-1} \sum_{j=1}^{k-2}Q^{-j}\le v,
\end{aligned}
\end{equation}
where the sum is zero for $k=2$. In particular,
\begin{equation}\label{eq:iv-basic-product}
Q^k> \binom{n}{k-1}\binom{n-2}{k-1}.
\end{equation}
Moreover, incorporating the known incidence counts at the points of $\mathcal R$ yields the refined necessary conditions:
\begin{equation}\label{eq:iv-refined-finite}
\begin{gathered}
v\ge n+\binom{n-2}{k-1},\qquad T_1\ge0,\qquad
S_1^2\le \left(v-n-\binom{n-2}{k-1}\right)T_1.
\end{gathered}
\end{equation}
Consequently, these bounds apply to every $(n,k,k)_Q$ MDP convolutional code of memory $1$.
\end{theorem}

\begin{proof}
For each point $P$ of $\operatorname{PG}(k-1,Q)$, let $h(P)=|\{H\in\mathcal H:P\in H\}|$ be the number of selected hyperplanes containing $P$. Unless otherwise specified, all sums over $P$ below range over the entire projective space. Counting the pairs $(P,H)$ with $H\in\mathcal H$ and $P\in H$, first by points and then by hyperplanes, gives
\[
\sum_P h(P) =\sum_{H\in\mathcal H}|H| =\binom{n}{k-1}\eta =S_0.
\]
For the second moment, $h(P)^2$ counts ordered pairs of hyperplanes in $\mathcal H$ through $P$, including pairs in which the two hyperplanes coincide. A pair of equal hyperplanes has $\eta$ common points, whereas a pair of distinct hyperplanes has $\xi$. Therefore,
\[
\begin{aligned}
\sum_P h(P)^2
&=\sum_{H,H'\in\mathcal H}|H\cap H'|\\
&=\binom{n}{k-1}\eta +\binom{n}{k-1}\left(\binom{n}{k-1}-1\right)\xi\\
&=\binom{n}{k-1}Q^{k-2} +\binom{n}{k-1}^{2}\xi=T_0,
\end{aligned}
\]
where the last line follows from $\eta-\xi=Q^{k-2}$ and the definition of $T_0$.

By Lemma~\ref{lem:iv-projective-configuration}, the $\binom{n-2}{k-1}$ points of $\mathcal P$ all have incidence count zero. Deleting these points does not change either sum. The Cauchy-Schwarz inequality on the remaining points therefore gives $S_0^2\le\bigl(v-\binom{n-2}{k-1}\bigr)T_0$. Substituting the definitions of $S_0,T_0$ and dividing by $\binom{n}{k-1}>0$, we obtain
\[
\binom{n}{k-1}\eta^2 \le \left(v-\binom{n-2}{k-1}\right) \left(Q^{k-2}+\binom{n}{k-1}\xi\right).
\]
Using $\eta^2=Q^{k-2}+\xi v$ and cancelling the common term $\binom{n}{k-1}\xi v$ gives
\begin{equation}\label{eq:iv-basic-geometric}
\begin{aligned}
\xi\binom{n}{k-1}\binom{n-2}{k-1}
+ Q^{k-2}\left(\binom{n}{k-1} +\binom{n-2}{k-1}\right) \le Q^{k-2}v.
\end{aligned}
\end{equation}
Since $\xi/Q^{k-2}=\sum_{j=1}^{k-2}Q^{-j}$, division by $Q^{k-2}$ proves \eqref{eq:iv-basic-finite}.

To prove \eqref{eq:iv-basic-product}, suppose instead that $\binom{n}{k-1}\binom{n-2}{k-1}\ge Q^k$. Since $\xi\ge0$, \eqref{eq:iv-basic-geometric} then implies
\[
\binom{n}{k-1}+\binom{n-2}{k-1} \le v-Q^2\xi=Q+1.
\]
On the other hand, the arithmetic-geometric mean inequality gives
\[
\begin{aligned}
\binom{n}{k-1}+\binom{n-2}{k-1} &\ge2\sqrt{\binom{n}{k-1}\binom{n-2}{k-1}}
\ge2Q^{k/2}>Q+1,
\end{aligned}
\]
where the strict inequality follows from $k\ge2$ and $Q\ge2$. This contradiction establishes \eqref{eq:iv-basic-product}.

We now use the exact incidence counts at the points of $\mathcal R$. By Lemma~\ref{lem:iv-projective-configuration}, $\mathcal R$ has $n$ points, is disjoint from $\mathcal P$, and satisfies $h(P)=\binom{n-1}{k-2}$ for every $P\in\mathcal R$. In particular, $v\ge n+\binom{n-2}{k-1}$. Removing these $n$ points from the two moment sums gives
\[
\begin{aligned}
\sum_{P\notin\mathcal R}h(P)
&=S_0-n\binom{n-1}{k-2}=S_1,\\
\sum_{P\notin\mathcal R}h(P)^2
&=T_0-n\binom{n-1}{k-2}^{2}=T_1.
\end{aligned}
\]
The second identity shows that $T_1\ge0$. Since the points of $\mathcal P$ contribute zero to both sums, these sums may be restricted further to the points outside $\mathcal R\cup\mathcal P$. There are $v-n-\binom{n-2}{k-1}$ such points. Another application of the Cauchy-Schwarz inequality therefore yields
\[
S_1^2\le \left(v-n-\binom{n-2}{k-1}\right)T_1.
\]
If no points remain, both sums are zero and the same inequality holds. This proves all the conditions in \eqref{eq:iv-refined-finite}.
\end{proof}

\begin{remark}\label{rem:iv-refinement-comparison}
\normalfont
When $T_1>0$, the basic and refined Cauchy-Schwarz inequalities give the respective upper bounds $v-S_0^2/T_0$ and $v-n-S_1^2/T_1$ on $\binom{n-2}{k-1}$. Using the definitions of $S_1,T_1$, we obtain
\[
\begin{aligned}
\left(v-\frac{S_0^2}{T_0}\right) -\left(v-n-\frac{S_1^2}{T_1}\right) = \frac{n\left(T_0-\binom{n-1}{k-2}S_0\right)^2} {T_0T_1} \ge0.
\end{aligned}
\]
Thus the refined upper bound is never larger than the basic one, and is strictly smaller unless $T_0=\binom{n-1}{k-2}S_0$. If $T_1=0$, the conditions in \eqref{eq:iv-refined-finite} force $S_1=0$. The definitions then give $S_0^2/T_0=n$, so the first condition in \eqref{eq:iv-refined-finite} implies \eqref{eq:iv-basic-finite}. Thus every field size satisfying \eqref{eq:iv-refined-finite} also satisfies \eqref{eq:iv-basic-finite}. In particular, when $k=2$, we have $v=Q+1$ and $S_1=T_1=0$. Both \eqref{eq:iv-basic-finite} and the first condition in \eqref{eq:iv-refined-finite} then reduce to $Q\ge2n-3$. In Section \ref{sec5}, we show that this bound can be strengthened to $Q\ge2n-1$, which is sharp in dimension two.
\end{remark}

\subsection{Bounds via Contraction}
\label{subsec:contraction-bounds}

We next apply the bounds of Theorem~\ref{thm:iv-finite-bounds} in lower-dimensional quotient spaces. For each $2\le r\le k$, we select $k-r$ columns from each block of $\mathcal M$ and pass to the quotient by their span. The images of the remaining columns form a matrix over the same field with parameters $(n-k+r,r)$. We show that this matrix retains the admissible-minor property, so both the basic and refined bounds remain applicable.

\begin{theorem}\label{thm:iv-contraction}
Suppose that $\mathcal M$ satisfies \eqref{eq:iv-admissible-minors}. For every integer $r$ with $2\le r\le k$, set $m=n-k+r$. Then all necessary conditions in Theorem~\ref{thm:iv-finite-bounds} remain valid with $(n,k)$ replaced by $(m,r)$ and $Q$ unchanged. In particular,
\begin{equation}\label{eq:iv-contraction-product}
Q^r> \binom{m}{r-1}\binom{m-2}{r-1}, \qquad m=n-k+r.
\end{equation}
Consequently, these bounds apply to every $(n,k,k)_Q$ MDP convolutional code of memory $1$.
\end{theorem}

\begin{proof}
Fix an integer $r$ with $2\le r\le k$. Using the column notation introduced above, write the columns in the two blocks of $\mathcal M$ as
\[
X_i=\begin{pmatrix}A_i\\0\end{pmatrix}, \qquad Y_i=\begin{pmatrix}B_i\\C_i\end{pmatrix}, \qquad i\in[n].
\]
Let $U=\operatorname{span}\{X_i:i\in[n]\}$. Since $A$ has rank $k$, we have $U=\mathbb F_Q^k\times\{0\}$ and $\dim U=k$.

Choose subsets $I_X,I_Y\subseteq[n]$ with $|I_X|=|I_Y|=k-r$, and define
\[
\begin{aligned}
W={}\operatorname{span}\{X_i:i\in I_X\} +\operatorname{span}\{Y_j:j\in I_Y\}.
\end{aligned}
\] The span of an empty family is understood to be $\{0\}$, so $W=\{0\}$ when $r=k$.

The columns of $C_{I_Y}$ are linearly independent. Hence a linear combination of the selected $Y_j$ can lie in $U$ only if all its coefficients are zero: this follows by inspecting the last $k$ coordinates. The selected $X_i$ are also linearly independent, because the columns of $A_{I_X}$ are independent. It follows that the $2(k-r)$ selected columns are linearly independent and that
\[
\begin{aligned}
\dim W=2(k-r), \quad
U\cap W=\operatorname{span}\{X_i:i\in I_X\}.
\end{aligned}
\]
In particular, $\dim(U\cap W)=k-r$.

Let $\pi:\mathbb F_Q^{2k}\to\mathbb F_Q^{2k}/W$
be the canonical quotient map.
The quotient space has dimension $2r$, and
\[
\dim\pi(U)=\dim U-\dim(U\cap W)=r.
\]
Remove the selected columns and consider the images of all remaining columns under $\pi$. Each block contains $n-(k-r)=m$ remaining columns. Moreover, the remaining first-block images span $\pi(U)$, since the removed first-block columns map to zero.

We now verify the required independence condition in the quotient. Take $S\subseteq[n]\setminus I_X$ and $J\subseteq[n]\setminus I_Y$ with $|S|\le r$ and $|S|+|J|=2r$. Together with the fixed columns indexed by $I_X$ and $I_Y$, these columns form a set of $2k$ original columns. Exactly $k-r+|S|\le k$ of them belong to the first block. Thus \eqref{eq:iv-admissible-minors} implies that all these $2k$ columns are linearly independent.

Suppose that their $2r$ remaining images were linearly dependent in the quotient. Then there would exist coefficients $\alpha_i$ for $i\in S$ and $\beta_j$ for $j\in J$, not all zero, such that
\[
\sum_{i\in S}\alpha_i X_i +\sum_{j\in J}\beta_j Y_j\in W.
\]
By the definition of $W$, the vector on the left can be expressed as a linear combination of the fixed columns. Moving this combination to the left would give a nonzero linear relation among the $2k$ original columns considered above. This contradicts their independence. Therefore every such set of $2r$ quotient columns is linearly independent.

Choose a basis of $\mathbb F_Q^{2k}/W$ whose first $r$ vectors form a basis of $\pi(U)$, and index the remaining columns in each block by $[m]$. In these coordinates, the quotient columns form a matrix
\[
\mathcal M'= \begin{pmatrix} A'&B'\\ 0&C' \end{pmatrix},
\]
where $A',B',C'\in\mathbb F_Q^{r\times m}$. The independence just proved says precisely that $\mathcal M'$ satisfies the admissible-minor property with parameters $(m,r)$. 

Finally, $m-2r=n-k-r\ge n-2k>0$, so $m>2r$. Applying Theorem~\ref{thm:iv-finite-bounds} to $\mathcal M'$ proves all the asserted bounds.
\end{proof}

We apply the basic finite bound \eqref{eq:iv-basic-finite} to the contracted parameters $(m,2)$. At $r=2$, the third term on the left vanishes because $\sum_{j=1}^{r-2}Q^{-j}$ is an empty sum, and the right-hand side is $v=1+Q$. The inequality therefore reduces to
\[
\binom{m}{1}+\binom{m-2}{1} = m+(m-2)\le Q+1.
\]
Substituting $m=n-k+2$ gives \begin{equation}\label{eq:iv-linear-contraction} Q\ge 2m-3=2n-2k+1. \end{equation} 

For a fixed pair $(n,k)$, the necessary conditions obtained for all $2\le r\le k$ must hold simultaneously. The choice $r=k$ recovers the bounds of Theorem~\ref{thm:iv-finite-bounds}, while smaller values of $r$ provide additional conditions on the same field size $Q$. We will examine their  asymptotic consequences in the next subsection.

\subsection{Asymptotic Consequences}
\label{subsec:bounds-consequences}

We now examine the asymptotic consequences of the preceding bounds. We derive asymptotic lower bounds as $n\to\infty$ for fixed dimensions $k\ge3$, with a refinement for $k=3$. For dimensions growing with $n$, we obtain, in particular, $Q=\Omega_R(n^2/(\ln n)^2)$ at each fixed code rate $R=k/n\in(0,1/2)$. Throughout this subsection, $\ln$ denotes the natural logarithm.

We begin with fixed dimensions $k\ge3$, for which the following corollary establishes a superlinear lower bound on the field size as $n\to\infty$.

\begin{corollary}[Fixed dimension]
\label{cor:iv-fixed-dimension}
For each fixed $k\ge3$, any family of $(n,k,k)_Q$ MDP convolutional codes satisfies
\begin{equation}\label{eq:iv-fixed-asymptotic}
Q=\Omega_k\!\left(n^{2-2/k}\right)
\end{equation}
as $n\to\infty$.
\end{corollary}

\begin{proof}
For fixed $k$, write
\[
\begin{aligned}
\binom{n}{k-1}&=\frac{n^{k-1}}{(k-1)!} \prod_{j=0}^{k-2}\left(1-\frac{j}{n}\right),\\
\binom{n-2}{k-1}&=\frac{n^{k-1}}{(k-1)!}\prod_{j=2}^{k}\left(1-\frac{j}{n}\right).
\end{aligned}
\]
Each product contains $k-1$ factors, all tending to $1$ as $n\to\infty$. Since $k$ is fixed, both products therefore tend to $1$. Multiplying the two identities and taking the $k$th root gives
\[
\left[ \binom{n}{k-1}\binom{n-2}{k-1} \right]^{1/k} \sim \frac{n^{2-2/k}}{((k-1)!)^{2/k}}
\]
as $n\to\infty$. Combining this with \eqref{eq:iv-basic-product} proves \eqref{eq:iv-fixed-asymptotic}.

\end{proof}

The exponent $2-2/k$ tends to $2$ as $k$ increases. Consequently, there is no $\alpha<2$ such that every fixed $k\ge3$ admits a family of these codes with unbounded length and $Q=O_k(n^\alpha)$.

For $k=3$, Corollary~\ref{cor:iv-fixed-dimension} gives $Q=\Omega(n^{4/3})$. The refined bound of Theorem~\ref{thm:iv-finite-bounds} yields the following cubic inequality and asymptotic estimate.

\begin{corollary}[Dimension three]
\label{cor:iv-dimension-three}
For $n>6$, every $(n,3,3)_Q$ MDP convolutional code satisfies
\begin{equation}\label{eq:iv-cubic-bound}
\begin{aligned}
Q^3+(3-2n)Q^2+(n^2-2n)Q \ge \frac{(n-2)(n-1)(n^2-5n+8)}{4}.
\end{aligned}
\end{equation}
The corresponding cubic equation has a unique root $R_n$ in $[2n-5,\infty)$. Moreover, $Q\ge R_n$ and, as $n\to\infty$,
\begin{equation}\label{eq:iv-cubic-asymptotic}
R_n=2^{-2/3}n^{4/3}+O(n).
\end{equation}
\end{corollary}

\begin{proof}
When $k=3$, we have $v=Q^2+Q+1$, $\eta=Q+1$, and $\xi=1$. The definitions of $S_1$ and $T_1$ therefore give
\[
\begin{aligned}
S_1=\binom{n}{2}(Q-1), 
T_1=\binom{n}{2} \left(Q+\frac{(n-1)(n-4)}{2}\right).
\end{aligned}
\]
Let $\Phi_n(X)$ denote the left-hand side of \eqref{eq:iv-cubic-bound} minus its right-hand side, with $Q$ replaced by $X$. Substitution and expansion give
\[
\left(v-n-\binom{n-2}{2}\right)T_1-S_1^2 =\binom{n}{2}\Phi_n(Q).
\]
By \eqref{eq:iv-refined-finite}, the left-hand side is nonnegative. Since $\binom{n}{2}>0$, we obtain $\Phi_n(Q)\ge0$, proving \eqref{eq:iv-cubic-bound}.

By \eqref{eq:iv-linear-contraction}, we also have $Q\ge2n-5$. For $X\ge2n-5$, $\Phi_n''(X)=6X+6-4n\ge8(n-3)>0$, and $\Phi_n'(2n-5)=5(n-3)^2>0$. Thus $\Phi_n$ is strictly increasing on this interval. Moreover, $\Phi_n(2n-5) =-\frac{(n-6)(n-4)(n-3)^2}{4}<0$,
whereas $\Phi_n(X)\to\infty$ as $X\to\infty$. Hence there is a unique root $R_n$ in this interval, and $\Phi_n(Q)\ge0$ implies $Q\ge R_n$.

For the asymptotic estimate, observe that $\Phi_n(n^{4/3}) =\frac34n^4+O(n^{11/3})>0$ for all sufficiently large $n$. Since $n^{4/3}$ also lies in the interval of strict monotonicity, we obtain $R_n<n^{4/3}$, and hence $R_n=O(n^{4/3})$. Substituting this estimate into $\Phi_n(R_n)=0$ gives
\[
\begin{aligned}
R_n^3 ={}(2n-3)R_n^2-(n^2-2n)R_n+\frac{(n-2)(n-1)(n^2-5n+8)}{4} ={}\frac14n^4+O(n^{11/3}).
\end{aligned}
\]
Taking cube roots, we conclude that
\[
\begin{aligned}
R_n =2^{-2/3}n^{4/3}\bigl(1+O(n^{-1/3})\bigr)=2^{-2/3}n^{4/3}+O(n),
\end{aligned}
\]
which proves \eqref{eq:iv-cubic-asymptotic}.
\end{proof}

We next consider dimensions $k$ that grow with $n$. 

\begin{corollary}[Growing dimension]
\label{cor:iv-growing-dimension}
Let $N=n-k$. If $k\ge\lceil\ln N\rceil$, then every $(n,k,k)_Q$ MDP convolutional code satisfies
\begin{equation}\label{eq:iv-nearquadratic-finite}
Q>\frac{N^2}{e^2(\ln N)^2}.
\end{equation}
Moreover, as $N\to\infty$ under the same condition,
\begin{equation}\label{eq:iv-nearquadratic-asymptotic}
Q\ge(1-o(1))\frac{N^2}{(\ln N)^2},
\end{equation}
where the $o(1)$ term is $O(\ln\ln N/\ln N)$, with both the implied constant and the threshold for $N$ independent of $k$.
\end{corollary}

\begin{proof}
Set $r=\lceil\ln N\rceil$. Since $N=n-k\ge3$, we have $r\ge2$, while the hypothesis gives $r\le k$. We may therefore apply the contraction bound \eqref{eq:iv-contraction-product} at dimension $r$ and length $N+r$. Using
\[
\begin{aligned}
\binom{N+r}{r-1} &=\frac{1}{(r-1)!}\prod_{j=2}^{r}(N+j) \ge\frac{N^{r-1}}{(r-1)!},\\ \binom{N+r-2}{r-1} &=\frac{1}{(r-1)!}\prod_{j=0}^{r-2}(N+j) \ge\frac{N^{r-1}}{(r-1)!},
\end{aligned}
\]
and taking the $r$th root, we obtain \begin{equation}\label{eq:iv-factorial-bound} Q>F_N:=\frac{N^{2-2/r}}{((r-1)!)^{2/r}}.
\end{equation} Since $1\le r-1\le\ln N\le r$, we have
\[
\begin{aligned}
N^{2-2/r} =N^2\exp\!\left(-\frac{2\ln N}{r}\right) \ge e^{-2}N^2, ((r-1)!)^{2/r} \le(r-1)^{2-2/r}  \le(r-1)^2 \le(\ln N)^2.
\end{aligned}
\]
Substituting these estimates into \eqref{eq:iv-factorial-bound} proves \eqref{eq:iv-nearquadratic-finite}.

For the asymptotic estimate, applying Stirling's formula to $r!$ and using $(r-1)!=r!/r$ gives $\ln((r-1)!)=r\ln r-r+O(\ln r)$. Since $r=\ln N+O(1)$, we obtain
\[
\begin{aligned}
\ln F_N &=\left(2-\frac2r\right)\ln N -\frac2r\ln((r-1)!)\\
&=2\ln N-2\ln r+2-\frac{2\ln N}{r} +O\!\left(\frac{\ln r}{r}\right)\\
&=2\ln N-2\ln\ln N +O\!\left(\frac{\ln\ln N}{\ln N}\right).
\end{aligned}
\]
The last equality uses $\ln r=\ln\ln N+O(1/\ln N)$ and $1-\ln N/r=O(1/\ln N)$. Exponentiating gives
\[
F_N =\frac{N^2}{(\ln N)^2} \left( 1+O\!\left(\frac{\ln\ln N}{\ln N}\right) \right).
\]
Together with \eqref{eq:iv-factorial-bound}, this proves \eqref{eq:iv-nearquadratic-asymptotic}. The implied constant in the relative error and the threshold for $N$ are independent of $k$, since $r$ depends only on $N$.
\end{proof}

In particular, consider a family with fixed rate $R=k/n\in(0,1/2)$ and $n\to\infty$. Since $k=Rn$ grows linearly with $n$, the condition $k\ge\lceil\ln(n-k)\rceil$ holds for all sufficiently large $n$. Using $N=(1-R)n$ and $\ln N=\ln n+\ln(1-R)$, Corollary~\ref{cor:iv-growing-dimension} gives
\begin{equation}\label{eq:iv-fixed-rate-lower}
Q\ge(1-o(1)) \frac{(1-R)^2n^2}{(\ln n)^2}.
\end{equation}
Consequently, for every fixed rate $R\in(0,1/2)$, we obtain the lower bound $Q=\Omega_R(n^2/\ln^2 n)$.

\section{Exact Field-Size Characterization in Dimension Two}
\label{sec5}

We now turn to the case $k=2$, for which the general lower bound in~\eqref{eq:iv-linear-contraction} gives $Q\geq 2n-3$. We sharpen this bound to $Q\geq 2n-1$ and show that this condition is also sufficient. The main result of this section is the following complete characterization of the admissible field sizes.

\begin{theorem}
\label{thm:dimension-two-characterization}
Let $n\geq 5$ be an integer and $Q$ a prime power. An $(n,2,2)_Q$ MDP convolutional code exists if and only if $Q\geq 2n-1$.
\end{theorem}

In particular, for every $n\geq 5$, the minimum field size for an $(n,2,2)$ MDP convolutional code is the smallest prime power greater than or equal to $2n-1$.

The proof of Theorem~\ref{thm:dimension-two-characterization} proceeds in two steps. In Subsection~\ref{subsec:dimension-two-lower-bound}, we establish the necessity of the bound by ruling out the two cases $Q=2n-3$ and $Q=2n-2$. In Subsection~\ref{subsec:even-characteristic-construction}, we establish sufficiency by combining our construction in odd characteristic from Section~\ref{sec3} with a new construction in even characteristic.

\subsection{A Sharp Lower Bound in Dimension Two}
\label{subsec:dimension-two-lower-bound}

We retain the notation of Section~\ref{sec4} and assume that $k=2$ and $n\geq 5$. Our goal is to show that the admissible-minor property~\eqref{eq:iv-admissible-minors} implies $Q\geq 2n-1$. The key step is to compare the directions determined by two affine arcs obtained by projecting the column points of $Y$ from two distinct centers. We first recall some basic notions from finite geometry.

A set of $m$ points in $\operatorname{PG}(2,Q)$ is called an \emph{$m$-arc} if no three of its points are collinear. Let $K$ be an $m$-arc and let $\ell$ be a line disjoint from $K$. Taking $\ell$ as the line at infinity, we may regard $K$ as an affine $m$-arc in $\mathbb F_Q^2$. A line joining two distinct points of $K$ is called a \emph{secant} of $K$, and its intersection with $\ell$ is called the \emph{direction} of the secant. Identifying $\ell$ with $\operatorname{PG}(1,Q)$, we denote the set of directions determined by $K$ by
\[
\mathcal D(K)=\{[x-y]:x,y\in K,\ x\ne y\}.
\]

For each $x\in K$, the $m-1$ secants joining $x$ to the other points of $K$ have pairwise distinct directions, since no three points of $K$ are collinear. Hence $|\mathcal D(K)|\geq m-1.$ If equality holds, then for every $x\in K$ and every $d\in\mathcal D(K)$, there is exactly one secant of $K$ through $x$ with direction $d$. Consequently, for each $d\in\mathcal D(K)$, the secants of direction $d$ partition $K$ into pairs.

In particular, equality in $|\mathcal D(K)|\geq m-1$ requires $m$ to be even. The following lemma shows that, in even characteristic, an affine arc of even size cannot determine exactly one more direction. This result is known for $m\geq 5$ \cite[Lemma~2]{faina2013embedding}. For completeness, we give an elementary proof that also covers the case $m=4$.

\begin{lemma}
\label{lem:direction-parity}
Let $Q$ be even and let $K$ be an affine $m$-arc in $\mathbb F_Q^2$, where $m\geq 4$ is even. Then $|\mathcal D(K)|\ne m$.
\end{lemma}

\begin{proof}
Suppose, for a contradiction, that $|\mathcal D(K)|=m$. For each $d\in\mathcal D(K)$, let $t_d$ denote the number of points of $K$ that lie on no secant of direction $d$. Since the $m-1$ secants through each point of $K$ have pairwise distinct directions, exactly one direction in $\mathcal D(K)$ is missing at each point. Hence
\[
\sum_{d\in\mathcal D(K)}t_d=m.
\]
For each $d\in\mathcal D(K)$, the secants of direction $d$ partition the remaining $m-t_d$ points into pairs. Since $m$ is even, so is $t_d$. It follows that $t_d=0$ for at least $m/2$ directions in $\mathcal D(K)$. Moreover, since $t_d\leq m-2$ for every $d\in\mathcal D(K)$, at least two of the $t_d$ are positive. Thus there exists $d_0\in\mathcal D(K)$ such that $0<t_{d_0}\leq m/2.$

Since $m$ is even and $m\leq Q+1$, we have $m\leq Q$. After a suitable linear change of coordinates, we may assume that the vertical direction does not belong to $\mathcal D(K)$ and identify each direction in $\mathcal D(K)$ with its slope. Let $t=t_{d_0}$ and let $c_1,\ldots,c_t$ be the distinct intercepts of the lines of slope $d_0$ that meet $K$ in exactly one point. Define
\[
f(X)=\prod_{i=1}^{t-1}(X-c_i), \qquad F(Y)=\sum_{(a,b)\in K}f(b-aY).
\]
Clearly, $\deg F\leq t-1<m/2$.

For each $d\in\mathcal D(K)$ with $t_d=0$, the secants of slope $d$ partition $K$ into pairs. The two points in each pair have the same value of $b-ad$, so their contributions to $F(d)$ cancel in characteristic two. Hence $F(d)=0$ for at least $m/2$ distinct values of $d$. It follows that $F(Y)$ is identically zero.

On the other hand, for $d=d_0$, the contributions from the points lying on secants of slope $d_0$ again cancel in pairs. Consequently,
\[
F(d_0)=\sum_{i=1}^{t}f(c_i) =f(c_t) =\prod_{i=1}^{t-1}(c_t-c_i)\ne 0,
\]
a contradiction.
\end{proof}

For even $Q$ and even $m\geq 4$, Lemma~\ref{lem:direction-parity} implies that an affine $m$-arc determining at most $m$ directions must determine exactly $m-1$ directions. We next show that, when $m=Q/2$, these $m-1$ directions determine the arc up to multiplication by a nonzero scalar, provided that the arc contains the origin.

\begin{lemma}
\label{lem:direction-set-rigidity}
Let $Q=2^h$ and $m=Q/2$. Let $K,L\subseteq\mathbb F_Q^2$ be two affine $m$-arcs containing the origin. If
\[
\mathcal D(K)=\mathcal D(L) \qquad\text{and}\qquad |\mathcal D(K)|=m-1,
\]
then there exists $\lambda\in\mathbb F_Q^\times$ such that $L=\lambda K$.
\end{lemma}

The proof of Lemma~\ref{lem:direction-set-rigidity} is given in Appendix~\ref{app:direction-set-rigidity}.

We are now ready to establish the sharp lower bound on $Q$ in dimension two.

\begin{theorem}
\label{thm:dimension-two-lower-bound}
Let $k=2$ and $n\geq 5$. If $\mathcal M$ satisfies the admissible-minor property~\eqref{eq:iv-admissible-minors}, then $Q\geq 2n-1.$
\end{theorem}

\begin{proof}
Following the notation of Section~\ref{sec4}, write the columns
in the two blocks of $\mathcal M$ as
\[
X_i=\begin{pmatrix}A_i\\0\end{pmatrix},
\qquad
Y_i=\begin{pmatrix}B_i\\C_i\end{pmatrix},
\qquad i\in[n],
\]
and let $U=\mathbb F_Q^2\times\{0\}$. Recall that every two columns of $A$, every two columns of $C$, and every four columns of $Y$ are linearly independent. Moreover, by~\eqref{eq:iv-admissible-minors}, the four columns $X_i,Y_r,Y_s,Y_t$ are linearly independent for any $i\in[n]$ and any three distinct indices $r,s,t\in[n]$.

Since $C_{n-1}$ and $C_n$ are linearly independent, the first two standard basis vectors of $\mathbb F_Q^4$, together with $Y_{n-1}$ and $Y_n$, form a basis of $\mathbb F_Q^4$. With respect to this basis, and after scaling each of the remaining columns of $Y$ by a suitable nonzero scalar, we may write
\[
Y_{n-1}= \begin{pmatrix}
0\\0\\1\\0
\end{pmatrix},
\qquad
Y_n= \begin{pmatrix}
0\\0\\0\\1
\end{pmatrix},
\qquad
Y_j= \begin{pmatrix}
a_j\\b_j\\1\\z_j
\end{pmatrix},
\quad j\in[n-2].
\]
Indeed, the linear independence of $C_j$ and $C_n$ ensures that the third coordinate of $Y_j$ is nonzero before scaling. The linear independence of every two columns of $C$ further implies that $z_1,\ldots,z_{n-2}$ are nonzero and pairwise distinct. Note that this change of basis leaves the coordinates of the columns $X_i$ unchanged.

Projecting the remaining column points of $Y$ from $[Y_n]$ amounts to deleting the fourth coordinate. Taking the image of $\mathbb P(U)$ as the line at infinity, we obtain the affine point set
\[
K=\{(0,0)\}\cup \{(a_j,b_j):j\in[n-2]\}.
\]
Similarly, projecting the remaining column points of $Y$ from $[Y_{n-1}]$ amounts to deleting the third coordinate. After normalizing the last coordinate to one, we obtain
\[
L=\{(0,0)\}\cup \left\{ \left(\frac{a_j}{z_j},\frac{b_j}{z_j}\right): j\in[n-2] \right\}.
\]
Under both projections, each point $[a:b:0:0]$ of $\mathbb P(U)$ corresponds to the direction $[a:b]$. Thus the directions in the two affine planes are naturally identified with the points of the same projective line $\operatorname{PG}(1,Q)$.

Since every four columns of $Y$ are linearly independent, any three of the remaining column points are noncollinear after either projection. Thus $K$ and $L$ are affine $(n-1)$-arcs. Recall that $\mathcal R=\{[A_i]:i\in[n]\}$ consists of $n$ distinct points of $\operatorname{PG}(1,Q)$. If a secant of either arc had direction $[A_i]$, then the two corresponding columns of $Y$, together with the column of $Y$ defining the projection center and $X_i$, would be linearly dependent, contradicting \eqref{eq:iv-admissible-minors}. Hence
\[
\mathcal D(K)\cap\mathcal R =\mathcal D(L)\cap\mathcal R =\varnothing.
\]
Since $\operatorname{PG}(1,Q)$ has $Q+1$ points, it follows that $n-2\leq|\mathcal D(K)|,|\mathcal D(L)|\leq Q+1-n.$ In particular, $Q\geq 2n-3$.

We first rule out the case $Q=2n-3$. This also follows from \cite[Theorem~2.3(b)]{beutelspacher19932}, but we include a direct argument for completeness. Suppose that $Q=2n-3$ and regard $\mathcal R$ as a subset of the line at infinity of the affine plane containing $K$. Then $|K\cup\mathcal R|=(n-1)+n=Q+2.$ Since $K$ is an arc and its secants avoid $\mathcal R$, every line through a point of $K$ contains at most one other point of $K\cup\mathcal R$.

Choose three points of $K$ as the coordinate vertices $[1:0:0]$, $[0:1:0]$, and $[0:0:1]$. None of the remaining $Q-1$ points of $K\cup\mathcal R$ lies on a line joining two of these vertices. Thus they can be written as
\[
[1:u_j:v_j],\qquad u_j,v_j\in\mathbb F_Q^\times,\quad j\in[Q-1].
\]
Considering the lines through each of the three coordinate vertices, we see that the sequences $(u_j)$, $(v_j)$, and $(v_j/u_j)$ are each permutations of $\mathbb F_Q^\times$. Since $Q$ is odd, the product of all nonzero elements of $\mathbb F_Q$ is $-1$. Consequently,
\[
-1 =\prod_{j=1}^{Q-1}\frac{v_j}{u_j} =\frac{\prod_{j=1}^{Q-1}v_j}  {\prod_{j=1}^{Q-1}u_j} =1,
\]
a contradiction. Hence $Q\geq 2n-2$.

It remains to rule out the case $Q=2n-2$. Suppose, for a contradiction, that $Q=2n-2$. Since $Q$ is an even prime power, we have $Q=2^h$ for some $h\geq 3$. Set $m=n-1=Q/2$. Then $m\geq 4$ is even, and the preceding bounds on the numbers of directions give $m-1\leq|\mathcal D(K)|,|\mathcal D(L)|\leq m.$ By Lemma~\ref{lem:direction-parity}, neither arc can determine exactly $m$ directions. Therefore,
\[
|\mathcal D(K)|=|\mathcal D(L)|=m-1.
\]

Since both arcs contain the origin, the $m-1$ secants through the origin exhaust their respective direction sets. It follows that
\[
\begin{aligned}
\mathcal D(K) =\{[a_j:b_j]:j\in[n-2]\} =\{[a_j/z_j:b_j/z_j]:j\in[n-2]\} =\mathcal D(L).
\end{aligned}
\]
Applying Lemma~\ref{lem:direction-set-rigidity}, we obtain $L=\lambda K$ for some $\lambda\in\mathbb F_Q^\times$.

Since $K$ is an arc containing the origin, its nonzero points determine pairwise distinct directions from the origin. For each $j\in[n-2]$, the points $(a_j/z_j,b_j/z_j)$ and $(a_j,b_j)$ determine the same direction from the origin. Hence
\[
\left(\frac{a_j}{z_j},\frac{b_j}{z_j}\right) =\lambda(a_j,b_j), \qquad j\in[n-2].
\]
It follows that $z_j=\lambda^{-1}$ for every $j\in[n-2]$, contradicting the pairwise distinctness of $z_1,\ldots,z_{n-2}$. This proves that $Q\geq 2n-1$.
\end{proof}

\subsection{A Construction in Even Characteristic}
\label{subsec:even-characteristic-construction}

For odd $Q$, Theorem~\ref{thm:construction-mdp} with $k=2$ and $q=Q$ shows that the condition $Q\geq 2n-1$ is sufficient. It remains to consider even $Q$, for which the bound is equivalent to $Q\geq 2n$.

Let $Q=2^h$ and fix an integer $n$ with $5\leq n\leq Q/2$. The absolute trace $\operatorname{Tr}\colon\mathbb F_Q\to\mathbb F_2$ is defined by
\[
\operatorname{Tr}(x)=\sum_{i=0}^{h-1}x^{2^i}.
\]
The trace map is $\mathbb F_2$-linear and is nonzero since the trace polynomial has degree $Q/2<Q$. Hence its kernel $H=\ker\operatorname{Tr}$ has size $Q/2\geq n$. In the following construction, we choose the evaluation points from $H$ and use an element of trace one to ensure that all admissible minors of $G_1^c$ involving exactly one column from the first block are nonzero.

Choose $c\in\mathbb F_Q$ with $\operatorname{Tr}(c)=1$ and any $n$ distinct elements $x_1,\ldots,x_n\in H$. Define $G_0,G_1\in\mathbb F_Q^{2\times n}$ by
\[
G_0= \begin{pmatrix}
1 & \cdots & 1\\
x_1 & \cdots & x_n
\end{pmatrix},
\qquad
G_1= \begin{pmatrix}
x_1^2 & \cdots & x_n^2\\
x_1^3+cx_1^2 & \cdots & x_n^3+cx_n^2
\end{pmatrix}.
\]

\begin{theorem}
\label{thm:even-characteristic-construction}
Let $G(D)=G_0+G_1D\in\mathbb F_Q[D]^{2\times n}$ be the polynomial matrix constructed above. Then $G(D)$ is basic and row-reduced, and the convolutional code $\mathcal C=\{u(D)G(D):u(D)\in\mathbb F_Q[D]^2\}$ has degree $2$ and memory $1$. Moreover, its first two column distances satisfy $d_0^c(\mathcal C)=n-1$ and $d_1^c(\mathcal C)=2n-3$. Consequently, $\mathcal C$ is an $(n,2,2)_Q$ MDP convolutional code.
\end{theorem}

\begin{proof}
We first verify that $G_1^c$ satisfies the admissible-minor property~\eqref{eq:iv-admissible-minors}. Let $S,J\subseteq[n]$ satisfy $|S|\leq 2$ and $|J|=4-|S|$. Following the notation of Lemma~\ref{lem:admissible-minors}, write
\[
Q_{S,J}= \begin{pmatrix}
(G_0)_S & (G_1)_J\\
0 & (G_0)_J
\end{pmatrix}.
\]

If $|S|=2$, then $|J|=2$ and $\det Q_{S,J}=\det((G_0)_S)\det((G_0)_J)\ne 0,$ since both diagonal blocks are Vandermonde matrices with distinct evaluation points.

If $S=\varnothing$, adding $c$ times the first row of $Q_{S,J}$ to the second yields, up to a row permutation, a Vandermonde matrix on the four distinct evaluation points indexed by $J$. Hence $\det Q_{S,J}\ne 0$.

Finally, let $S=\{i\}$ and $J=\{r,s,t\}$. Applying the same row operation and using the fact that $\mathbb F_Q$ has characteristic two, we obtain
\[
\begin{aligned}
\det Q_{S,J}
&=\begin{vmatrix}
1 & x_r^2 & x_s^2 & x_t^2\\
x_i+c & x_r^3 & x_s^3 & x_t^3\\
0 & 1 & 1 & 1\\
0 & x_r & x_s & x_t
\end{vmatrix}=(x_i+c+x_r+x_s+x_t)(x_r+x_s)(x_r+x_t)(x_s+x_t).
\end{aligned}
\]
The last equality follows by adding the second column to each of
the last two columns and expanding along the third row.
Since $x_i,x_r,x_s,x_t\in H$, we have
\[
\operatorname{Tr}(x_i+c+x_r+x_s+x_t)=\operatorname{Tr}(c)=1.
\]
Thus the first factor is nonzero. The remaining factors are nonzero since $x_r,x_s,x_t$ are pairwise distinct. Hence all admissible minors of $G_1^c$ are nonzero.

The case $S=\varnothing$ also shows that the second block of $G_1^c$ has row rank~$4$. As in the proof of Theorem~\ref{thm:construction-mdp}, this rank condition implies that $G(D)$ is basic and row-reduced, with both row degrees equal to~$1$. Thus $\mathcal C$ has degree~$2$ and memory~$1$.

Since $n\geq 5$, we have $L=1$. The characterization following Lemma~\ref{lem:2.2} now shows that $\mathcal C$ is MDP with the stated column distances.
\end{proof}

We now combine the lower bound in Theorem~\ref{thm:dimension-two-lower-bound} with our constructions in odd and even characteristic to prove the main result of this section.

\begin{proof}[Proof of Theorem~\ref{thm:dimension-two-characterization}]
Suppose that an $(n,2,2)_Q$ MDP convolutional code exists, and let $G(D)$ be a basic and row-reduced generator matrix of this code. Since $n\geq 5$, we have $L=1$. By Lemma~\ref{lem:2.2}, the first truncated sliding generator matrix $G_1^c$ satisfies the admissible-minor property~\eqref{eq:iv-admissible-minors} with $k=2$. The lower bound in Theorem~\ref{thm:dimension-two-lower-bound} therefore gives $Q\geq 2n-1$.

Conversely, suppose that $Q\geq 2n-1$. For odd $Q$, Theorem~\ref{thm:construction-mdp} with $k=2$ and $q=Q$ yields the desired code over $\mathbb F_Q$ since $\lceil k/2\rceil=1$. For even $Q$, we necessarily have $Q\geq 2n$, and hence the existence of the desired code follows from Theorem~\ref{thm:even-characteristic-construction}.
\end{proof}

\section{Concluding Remarks}\label{sec6}

In this paper, we studied the field-size requirements of $(n,k,k)_Q$ MDP convolutional codes of memory $1$, where $k\ge2$ and $n>2k$. We first presented a unified construction over $\mathbb F_{q^{\lceil k/2\rceil}}$ for every odd prime power $q\ge2n-1$, based on polynomial evaluation and a Frobenius-norm argument. Compared with existing general constructions over the same base field, our construction reduces the extension degree from $k$ to $\lceil k/2\rceil$, thereby improving the field-size order from $O(n^k)$ to $O(n^{\lceil k/2\rceil})$ for fixed $k$. For $k=2,3$, it also matches the growth orders of the known specialized constructions. At any fixed rate $R=k/n\in(0,1/2)$, the construction reduces the leading coefficient of $n\log_2 n$ in $\log_2 Q$ from $R$ to $R/2$.

On the converse side, we derived field-size lower bounds for MDP convolutional codes of memory $1$ over finite fields of arbitrary characteristic. By translating the admissible-minor conditions into projective incidence configurations, refining the incidence counts at the original column points, and applying quotient-space contraction, we obtained general finite-parameter bounds. These bounds yield superlinear lower bounds in two asymptotic regimes. Specifically, we obtained $Q=\Omega_k(n^{2-2/k})$ for every fixed $k\ge3$ and $Q=\Omega_R(n^2/(\ln n)^2)$ for every fixed rate $R\in(0,1/2)$. These results provide new restrictions on the field sizes required by MDP convolutional codes with memory $1$.

Turning to dimension two, we established the sharp lower bound $Q\ge2n-1$ by analyzing the geometric configurations associated with the admissible minors. Combining this bound with our constructions in odd and even characteristic, we obtained a complete characterization of the admissible field sizes. In particular, for every $n\ge5$, an $(n,2,2)_Q$ MDP convolutional code exists if and only if $Q\ge2n-1$.

To illustrate these results, we compare in Table~\ref{tab:k2-field-size-comparison} the lower bounds on $Q$ derived from Theorems~\ref{thm:iv-contraction} and~\ref{thm:dimension-two-lower-bound} with the field sizes provided by our constructions and the cited algebraic constructions for selected code parameters. The field sizes for our constructions are obtained from Theorems~\ref{thm:construction-mdp} and~\ref{thm:even-characteristic-construction} in odd and even characteristic, respectively. For each construction, we report the smallest field size satisfying the explicit sufficient conditions used in the comparison. A dash indicates that the corresponding construction does not cover the specified code parameters.

\begin{table*}[t]
\centering
\caption{Lower Bounds on $Q$ and Field Sizes for Selected $(n,k,k)$ MDP Convolutional Codes}
\label{tab:k2-field-size-comparison}
\small
\setlength{\tabcolsep}{3pt}
\renewcommand{\arraystretch}{1.15}

\begin{tabular*}{\textwidth}{@{\extracolsep{\fill}}*{10}{c}@{}}
\toprule
& & \multicolumn{8}{c@{}}{Field size $Q$ for each construction}\\
\cmidrule{3-10}
\raisebox{2ex}[0pt][0pt]{$(n,k,k)$} & \raisebox{2ex}[0pt][0pt]{\makecell{Lower bound\\on $Q$}}
& \makecell{Alfarano et al.\\\cite{alfarano2024weighted}} & \makecell{Chen\\\cite{chen2022convolutional}}
& \makecell{Luo et al.\\\cite{luo2023construction}} & \makecell{Chen\\\cite{chen2023lower}}
& \makecell{Cheng\\\cite{cheng2026new}} & \makecell{Dang et al.\\\cite{dang2025matrix}}
& \makecell{Dang et al.\\\cite{dang2026design}} & This work\\
\midrule
$(5,2,2)$ &  9 &     49 &      625 &    49 &    49 &    13 &      64 &  25 & $\mathbf{9}$\\
$(8,2,2)$ & 16 &     81 &     4096 &   121 &    81 &    29 &     256 &  64 & $\mathbf{16}$\\
$(7,3,3)$ & 11 &    512 &   117649 &   512 &   512 & 15053 &    1331 & 343 & $\mathbf{169}$\\
$(9,4,4)$ & 13 & 161051 & 43046721 & 14641 & 14641 &   --- & 1048576 & --- & $\mathbf{289}$\\
\bottomrule
\end{tabular*}

\end{table*}

Finally, we highlight several open questions. For fixed $k\ge3$, narrowing the gap between the lower bounds and the construction sizes remains a natural direction, already in dimension three. At fixed rate, it would be interesting to determine whether the logarithmic factor in the lower bound can be removed. Further directions include extending our construction to fields of even characteristic for general dimensions and extending our methods to MDP convolutional codes with memory greater than $1$.

\appendices
\section{\texorpdfstring
  {Proof of \eqref{eq:minor-square-norm-product}}
  {Proof of the Norm-Square Property}}
\label{app:norm-square}

We retain the notation and algebraic setup of Section~\ref{sec3}. Let $g\in K_0^*$ and nonzero polynomials $F,H\in E[X]$ satisfy \eqref{eq:minor-low-degree-relation}, that is,
\[
\lambda\,\iota(g)\,F(a)=H(a)\quad\text{in }\mathcal A, \qquad \deg F+\deg H\le K-2.
\]
Our goal is to prove \eqref{eq:minor-square-norm-product}. We first establish a relation at every root of $F$, then combine these relations using resultants.

If $e=1$, then $K=2$ and the degree bound forces $F,H\in E^*=\mathbb F_q^*$. Since $F^\sigma=F$ and $[K_0:\mathbb F_q]=2$, the desired norm equals $F^4$ and is a nonzero square. Henceforth, assume $e\ge2$, and set $m=\deg F$.

The argument preceding \eqref{eq:minor-square-norm-product} establishes, using only \eqref{eq:minor-low-degree-relation} and Lemma~\ref{lem:lambda-frobenius}, that
\begin{equation}\label{eq:app-forward-identity}
HF^\sigma-\rho H^\sigma F=\omega P, \qquad P=\frac{p}{p_0},\qquad \omega\in E^*.
\end{equation}
For a polynomial or scalar $U$ over $E$, write $U^-=U^{\sigma^{-1}}$; for polynomials, this operation acts only on the coefficients. Since $p^-=p$, $p_0^-=p_{e-1}$, and $\rho^-=\rho$, applying $\sigma^{-1}$ to \eqref{eq:app-forward-identity} gives
\begin{equation}\label{eq:app-backward-identity}
H^-F-\rho HF^-=\omega^-P^-, \qquad P^-=\frac{p}{p_{e-1}}.
\end{equation}
Both \eqref{eq:app-forward-identity} and \eqref{eq:app-backward-identity} are polynomial identities in $E[X]$. Moreover, $P$ and $P^-$ are square-free, since they are products of distinct irreducible quadratics $p_j$.

To evaluate the relation involving $\iota(g)$, choose $w(X)\in\mathbb F_q[X]$ of degree less than $K$ such that $g=w(\theta)$. Then $\iota(g)=w(a)$, so the equality in \eqref{eq:minor-low-degree-relation} is equivalent to $H\equiv\Lambda wF\pmod p$ in $E[X]$. Since $w^\sigma=w^-=w$ and $p^\sigma=p^-=p$, we also have
\begin{equation}\label{eq:app-polynomial-congruences}
\begin{aligned}
H&\equiv\Lambda wF\pmod p,\\
H^\sigma&\equiv\Lambda^\sigma wF^\sigma\pmod p,\\
H^-&\equiv\Lambda^- wF^-\pmod p.
\end{aligned}
\end{equation}
All roots considered below lie in a fixed algebraic closure of $E$.

We first verify the coprimality relations
\begin{equation}\label{eq:app-coprimality}
\begin{aligned}
\gcd(F,F^\sigma)&=\gcd(F,F^-)=1,\\
\gcd(F,p_0)&=\gcd(F,p_{e-1})=1.
\end{aligned}
\end{equation}
Suppose that $\alpha$ is a common root of $F$ and $F^\sigma$. Equation~\eqref{eq:app-forward-identity} implies $P(\alpha)=0$, and hence $p(\alpha)=0$. The first two congruences in \eqref{eq:app-polynomial-congruences} then give $H(\alpha)=H^\sigma(\alpha)=0$. Consequently, both $HF^\sigma$ and $H^\sigma F$ are divisible by $(X-\alpha)^2$ over the algebraic closure. This contradicts \eqref{eq:app-forward-identity}, because $\omega\ne0$ and $P$ is square-free. Therefore $\gcd(F,F^\sigma)=1$. Applying $\sigma^{-1}$ to this coprimality relation gives $\gcd(F,F^-)=1$.

Next, if $\alpha$ were a common root of $F$ and $p_0$, then $H(\alpha)=0$ by \eqref{eq:app-polynomial-congruences}. The left-hand side of \eqref{eq:app-forward-identity} would therefore vanish at $\alpha$, whereas its right-hand side would be nonzero, since $\gcd(p_0,P)=1$. Thus $\gcd(F,p_0)=1$. The same argument, using \eqref{eq:app-backward-identity} and $\gcd(p_{e-1},P^-)=1$, proves $\gcd(F,p_{e-1})=1$. This establishes \eqref{eq:app-coprimality}. Since $p_{e-1}^\sigma=p_0$, it also follows that $\gcd(F^\sigma,p_0)=1$. In particular, $F(\theta)\ne0, F^\sigma(\theta)\ne0$.

We now show that every root $\alpha$ of $F$ satisfies
\begin{equation}\label{eq:app-root-ratio}
\frac{F^\sigma(\alpha)}{F^-(\alpha)} =-\frac{\rho\omega}{\omega^-} \frac{p_{e-1}(\alpha)}{p_0(\alpha)}.
\end{equation}
All four polynomial values occurring in these ratios are nonzero by \eqref{eq:app-coprimality}. We distinguish whether $\alpha$ is also a root of $H$.

\emph{Case 1: $H(\alpha)\ne0$.}
Evaluating \eqref{eq:app-forward-identity} and \eqref{eq:app-backward-identity} at $\alpha$ gives $H(\alpha)F^\sigma(\alpha)=\omega P(\alpha),  -\rho H(\alpha)F^-(\alpha)=\omega^-P^-(\alpha)$. Both $P(\alpha)$ and $P^-(\alpha)$ are nonzero. Dividing these equalities and using $Pp_0=P^-p_{e-1}=p$ gives \eqref{eq:app-root-ratio}.

\emph{Case 2: $H(\alpha)=0$.}
The same two polynomial identities now give $P(\alpha)=P^-(\alpha)=0$. Hence $\alpha$ is a root of $p_j$ for some $1\le j\le e-2$. By Lemma~\ref{lem:lambda-frobenius}, $\Lambda^\sigma\equiv\rho^{-1}\Lambda\pmod{p_j}$. Applying $\sigma^{-1}$ to the same congruence with index $j+1$, and using $p_{j+1}^-=p_j$, also gives $\Lambda^-\equiv\rho\Lambda\pmod{p_j}$. Set $\gamma=\Lambda(\alpha)w(\alpha)$. Evaluating \eqref{eq:app-polynomial-congruences} at $\alpha$ and using these two multiplier relations, we obtain $H^\sigma(\alpha)=\rho^{-1}\gamma F^\sigma(\alpha),  H^-(\alpha)=\rho\gamma F^-(\alpha)$.

Since $H(\alpha)=0$, we cannot use the division from Case~1. Instead, differentiate the exact polynomial identities \eqref{eq:app-forward-identity} and \eqref{eq:app-backward-identity}, and then evaluate at $\alpha$. Using $F(\alpha)=H(\alpha)=0$ and the preceding two
equalities yields
\begin{equation}\label{eq:app-derivative-identities}
\begin{aligned}
\omega P'(\alpha)
&=H'(\alpha)F^\sigma(\alpha) -\rho H^\sigma(\alpha)F'(\alpha)
=F^\sigma(\alpha) \bigl(H'(\alpha)-\gamma F'(\alpha)\bigr),\\
\omega^-(P^-)'(\alpha)
&=H^-(\alpha)F'(\alpha) -\rho H'(\alpha)F^-(\alpha)
=-\rho F^-(\alpha) \bigl(H'(\alpha)-\gamma F'(\alpha)\bigr).
\end{aligned}
\end{equation}
 Since $\alpha$ is a simple root of $P$, we have $\omega P'(\alpha)\ne0$. Thus the common factor $H'(\alpha)-\gamma F'(\alpha)$ is nonzero and may be cancelled. Dividing the two identities in \eqref{eq:app-derivative-identities}, we obtain
\[
\frac{F^\sigma(\alpha)}{F^-(\alpha)} =-\frac{\rho\omega}{\omega^-}  \frac{P'(\alpha)}{(P^-)'(\alpha)}.
\]
Finally, differentiating $Pp_0=P^-p_{e-1}$ at $\alpha$ and using $P(\alpha)=P^-(\alpha)=0$ gives $P'(\alpha)p_0(\alpha) =(P^-)'(\alpha)p_{e-1}(\alpha)$.
Both $P'(\alpha)$ and $(P^-)'(\alpha)$ are nonzero, because $P$ and $P^-$ are square-free. Therefore
\[
\frac{P'(\alpha)}{(P^-)'(\alpha)} =\frac{p_{e-1}(\alpha)}{p_0(\alpha)},
\]
which proves \eqref{eq:app-root-ratio} in Case~2 as well. Thus \eqref{eq:app-root-ratio} holds at every root of $F$.

For nonzero polynomials $U,V\in E[X]$, we use the convention
\[
\operatorname{Res}(U,V) =\operatorname{lc}(U)^{\deg V}  \prod_{U(\alpha)=0}V(\alpha),
\]
where $\operatorname{lc}(U)$ denotes the leading coefficient of $U$ and the roots of $U$ are counted with multiplicity. In particular, a nonzero constant $U$ is treated using the empty-product convention. The resultant is nonzero precisely when $U$ and $V$ are relatively prime. We also use the identities
\[
\begin{aligned}
\operatorname{Res}(U,V)
=(-1)^{\deg U\deg V}\operatorname{Res}(V,U);
\operatorname{Res}(U^\sigma,V^\sigma)
=\operatorname{Res}(U,V)^\sigma.
\end{aligned}
\]
The first follows by interchanging the root differences in the product formula; the second follows because the resultant is a polynomial with integer coefficients in the coefficients of $U$ and $V$.

Multiplying \eqref{eq:app-root-ratio} over all roots of $F$, counted with their multiplicities, gives
\begin{equation}\label{eq:app-resultant-ratio}
\frac{\operatorname{Res}(F,F^\sigma)}  {\operatorname{Res}(F,F^-)}= \left(-\frac{\rho\omega}{\omega^-}\right)^m \frac{\operatorname{Res}(F,p_{e-1})}  {\operatorname{Res}(F,p_0)}.
\end{equation}
Indeed, $F^\sigma$ and $F^-$ have the same degree $m$, while $p_{e-1}$ and $p_0$ both have degree $2$. Thus the leading-coefficient factors in the two resultant ratios cancel separately. If $m=0$, both resultant ratios equal $1$, so \eqref{eq:app-resultant-ratio} still holds. All resultants in \eqref{eq:app-resultant-ratio} are nonzero by \eqref{eq:app-coprimality}.

Write $N=N_{E/\mathbb F_q}$ for the remainder of the proof. Frobenius compatibility and the symmetry of the resultant give
\[
\operatorname{Res}(F,F^-)^\sigma =\operatorname{Res}(F^\sigma,F) =(-1)^{m^2}\operatorname{Res}(F,F^\sigma).
\]
Since $N(z^\sigma)=N(z)$ for every $z\in E^*$, it follows that
\[
N\!\left( \frac{\operatorname{Res}(F,F^\sigma)} {\operatorname{Res}(F,F^-)} \right) =(-1)^{em^2}.
\]
Also, $N(\omega^-)=N(\omega)$ and $\rho\in\mathbb F_q^*$, so
\[
N\!\left( \left(-\frac{\rho\omega}{\omega^-}\right)^m \right) =(-1)^{em}\rho^{em}.
\]
Taking $N$ on both sides of \eqref{eq:app-resultant-ratio} therefore yields
\[
(-1)^{em^2} =(-1)^{em}\rho^{em} N\!\left( \frac{\operatorname{Res}(F,p_{e-1})} {\operatorname{Res}(F,p_0)} \right).
\]
As $m^2-m$ is even, the signs cancel, and we conclude that
\begin{equation}\label{eq:app-resultant-norm-ratio}
N\!\left( \frac{\operatorname{Res}(F,p_{e-1})} {\operatorname{Res}(F,p_0)} \right)=\rho^{-em}.
\end{equation}

Since $p_0=X^2-\beta$ has roots $\theta$ and $-\theta$, and $[K_0:E]=2$, we have
\[
\begin{aligned}
\operatorname{Res}(F,p_0)
=\operatorname{Res}(p_0,F)
=F(\theta)F(-\theta)
=N_{K_0/E}\!\left(F(\theta)\right).
\end{aligned}
\]
Here the interchange of the two resultant arguments has sign $(-1)^{2m}=1$. Similarly, using $p_{e-1}^\sigma=p_0$, we obtain
\[
N_{K_0/E}\!\left(F^\sigma(\theta)\right) =\operatorname{Res}(F^\sigma,p_0) =\operatorname{Res}(F,p_{e-1})^\sigma.
\]
The tower property of the norm and its invariance under $\sigma$ now turn \eqref{eq:app-resultant-norm-ratio} into
\[
\frac{N_{K_0/\mathbb F_q}\!\left(F^\sigma(\theta)\right)} {N_{K_0/\mathbb F_q}\!\left(F(\theta)\right)} =\rho^{-em}.
\]
Finally, $\rho=c^2$ with $c\in\mathbb F_q^*$, and $F(\theta)\ne0$ was established above. Consequently,
\[
\begin{aligned}
N_{K_0/\mathbb F_q}\!\left(F(\theta)F^\sigma(\theta)\right)
=\rho^{-em}
  N_{K_0/\mathbb F_q}\!\left(F(\theta)\right)^2
=\left(c^{-em}
  N_{K_0/\mathbb F_q}\!\left(F(\theta)\right)\right)^2 \in \mathbb F_q^{*2}.
\end{aligned}
\]
This proves \eqref{eq:minor-square-norm-product}.

\section{Proof of Lemma~\ref{lem:direction-set-rigidity}}
\label{app:direction-set-rigidity}

Throughout this appendix, let $Q=2^h$ and $m=Q/2$. We first establish a uniqueness property of monic polynomials of degree $m$ over $\mathbb F_Q$ with a prescribed nonzero constant derivative.

\begin{lemma}
\label{lem:half-field-polynomial-uniqueness}
For each $c\in\mathbb F_Q^\times$, there exists at most one monic polynomial $P(X)\in\mathbb F_Q[X]$ of degree $m$ with $m$ distinct roots in $\mathbb F_Q$ satisfying $P(0)=0, P'(X)=c$.
\end{lemma}

\begin{proof}
Since $P(X)$ has $m$ distinct roots in $\mathbb F_Q$ and $Q=2m$, there exists a monic polynomial $V(X)\in\mathbb F_Q[X]$ of degree $m$ such that $P(X)V(X)=X^Q+X$. Differentiating both sides and using $P'(X)=c$, we obtain $cV(X)+P(X)V'(X)=1$. It follows that $P(X)\mid V(X)+c^{-1}$. Since both $P(X)$ and $V(X)+c^{-1}$ are monic of degree $m$, we have $V(X)=P(X)+c^{-1}$. Consequently,
\begin{equation}
\label{eq:app-b-polynomial-identity}
P(X)^2+c^{-1}P(X)=X^Q+X.
\end{equation}

Suppose that $P_1(X)$ and $P_2(X)$ both satisfy the stated conditions. Setting $E(X)=P_1(X)+P_2(X)$ and applying \eqref{eq:app-b-polynomial-identity} to $P_1(X)$ and $P_2(X)$ gives $E(X)^2+c^{-1}E(X)=0$. Since $\mathbb F_Q[X]$ is an integral domain, either $E(X)=0$ or $E(X)=c^{-1}$. The latter is impossible since $E(0)=0$. Hence $P_1(X)=P_2(X)$.
\end{proof}

We now use the preceding lemma to show that the common direction set of the two arcs determines their associated R\'edei polynomials up to a suitable scaling.

\begin{proof}[Proof of Lemma~\ref{lem:direction-set-rigidity}]
Let $K,L\subseteq\mathbb F_Q^2$ be two affine $m$-arcs containing the origin such that
\[
\mathcal D(K)=\mathcal D(L), \qquad |\mathcal D(K)|=m-1.
\]
Since $m-1<Q+1$, there exists a direction determined by neither arc. Applying the same invertible linear change of coordinates to both arcs, we may assume that the vertical direction does not belong to their common direction set. Identifying each direction with its slope, write
\[
D=\mathcal D(K)=\mathcal D(L)\subseteq\mathbb F_Q.
\]

For each $S\in\{K,L\}$, consider the R\'edei polynomial associated with $S$ (see, e.g., \cite[Section~3]{fancsali2013number}),
\[
R_S(X,Y)=\prod_{(a,b)\in S}(X+aY+b) \in\mathbb F_Q[X,Y].
\]
Since $|D|=m-1$, for each $d\in D$, the secants of slope $d$ partition $S$ into pairs. The two points in each pair have the same value of $ad+b$, since $\mathbb F_Q$ has characteristic two. Thus $R_S(X,d)$ is a square in $\mathbb F_Q[X]$, and hence
\[
\frac{\partial R_S}{\partial X}(X,d)=0 \qquad\text{for every }d\in D.
\]

Write
\[
\frac{\partial R_S}{\partial X}(X,Y) =\sum_{j=0}^{m-1}h_j(Y)X^j.
\]
Since $R_S(X,Y)$ has total degree $m$, we have $\deg h_j\leq m-1-j$. For each $j\geq 1$, the polynomial $h_j(Y)$ has degree at most $m-2$ and vanishes at all $m-1$ elements of $D$. It follows that $h_j(Y)$ is identically zero for every $j\geq 1$. Therefore, $\partial R_S/\partial X$ is independent of $X$.

Since $(0,0)\in S$, we have
\[
R_S(X,Y) =X\prod_{(a,b)\in S\setminus\{(0,0)\}}(X+aY+b).
\]
Consequently,
\[
\begin{aligned}
\frac{\partial R_S}{\partial X}(X,Y)=\frac{\partial R_S}{\partial X}(0,Y)=\prod_{(a,b)\in S\setminus\{(0,0)\}}(aY+b).
\end{aligned}
\]
As the vertical direction does not belong to $D$, we have $a\ne 0$ for every $(a,b)\in S\setminus\{(0,0)\}$. Moreover, the $m-1$ secants through the origin exhaust the direction set $D$, so
\[
D=\left\{\frac{b}{a}: (a,b)\in S\setminus\{(0,0)\}\right\}.
\]
Thus
\begin{equation}
\label{eq:app-b-redei-derivative}
\frac{\partial R_S}{\partial X}(X,Y) =c_S\prod_{d\in D}(Y+d),
\qquad
c_S=\prod_{(a,b)\in S\setminus\{(0,0)\}}a \in\mathbb F_Q^\times.
\end{equation}

We next show that, after scaling one of the two arcs by a suitable nonzero scalar, their associated R\'edei polynomials have the same partial derivative with respect to $X$. For any $\mu\in\mathbb F_Q^\times$, we have
\[
\begin{aligned}
R_{\mu L}(X,Y)=\prod_{(a,b)\in L}(X+\mu aY+\mu b)=\mu^mR_L(\mu^{-1}X,Y).
\end{aligned}
\]
Differentiating with respect to $X$ and using \eqref{eq:app-b-redei-derivative}, we obtain
\[
\begin{aligned}
\frac{\partial R_{\mu L}}{\partial X}(X,Y) =\mu^{m-1} \frac{\partial R_L}{\partial X}(\mu^{-1}X,Y) =\mu^{m-1}c_L\prod_{d\in D}(Y+d).
\end{aligned}
\]
Since $Q=2m$, we have $\gcd(m-1,Q-1)=\gcd(m-1,2m-1)=1$. Hence the map $\mu\mapsto\mu^{m-1}$ is a permutation of $\mathbb F_Q^\times$. We may therefore choose $\mu\in\mathbb F_Q^\times$ such that $\mu^{m-1}c_L=c_K$, which gives
\begin{equation}
\label{eq:app-b-equal-derivatives}
\frac{\partial R_K}{\partial X}(X,Y) =\frac{\partial R_{\mu L}}{\partial X}(X,Y) =c_K\prod_{d\in D}(Y+d).
\end{equation}

Fix any $y\in\mathbb F_Q\setminus D$. Since scaling by a nonzero scalar preserves directions, $\mathcal D(\mu L)=D$. Thus, for each $S\in\{K,\mu L\}$, the map $(a,b)\longmapsto ay+b$ is injective on $S$. Indeed, if two distinct points $(a_1,b_1),(a_2,b_2)\in S$ satisfied $a_1y+b_1=a_2y+b_2$, then $y=\frac{b_1+b_2}{a_1+a_2}\in D$, a contradiction. Here $a_1\ne a_2$ since the vertical direction does not belong to $D$.

It follows that $R_K(X,y)$ and $R_{\mu L}(X,y)$ are both monic polynomials of degree $m$ with $m$ distinct roots in $\mathbb F_Q$. Both polynomials vanish at $X=0$, since $K$ and $\mu L$ contain the origin. Furthermore, by \eqref{eq:app-b-equal-derivatives}, they have the same nonzero constant derivative $c_K\prod_{d\in D}(y+d)$. Applying Lemma~\ref{lem:half-field-polynomial-uniqueness}, we obtain
\[
R_K(X,y)=R_{\mu L}(X,y) \qquad\text{for every }y\in\mathbb F_Q\setminus D.
\]

Finally, since $|\mathbb F_Q\setminus D|=Q-(m-1)=m+1$, the two polynomials agree at $m+1$ distinct values of $Y$. Each coefficient of $R_K(X,Y)-R_{\mu L}(X,Y)$, viewed as a polynomial in $X$, has degree at most $m$ in $Y$ and therefore vanishes identically. Hence $R_K(X,Y)=R_{\mu L}(X,Y)$. Equivalently,
\[
\prod_{(a,b)\in K}(X+aY+b) = \prod_{(a,b)\in\mu L}(X+aY+b).
\]
By unique factorization in $\mathbb F_Q[X,Y]$ and the fact
that each linear factor is monic in $X$, we conclude that
$K=\mu L$. Taking $\lambda=\mu^{-1}$ gives $L=\lambda K$,
as desired.
\end{proof}

\section*{Acknowledgment}
During the preparation of this manuscript, the authors used OpenAI's ChatGPT (GPT-5.6 Sol, GPT-6 Astra, and GPT-6.2 Astra) to explore possible approaches, check some of the main proofs, and improve the exposition. The authors independently verified the mathematical content and references and take full responsibility for the manuscript.

%\section{Acknowledgement}
%The authors are grateful to the editor and the anonymous reviewers for their valuable comments which have highly improved the manuscript.

\bibliographystyle{IEEEtran}
\bibliography{ref}

\end{document}